\documentclass[onecolumn]{DDLabJournalPaper}

\usepackage{pgfplotstable}
\usepackage{float}
\usetikzlibrary{decorations.pathreplacing}

\tcbset{ddjcallout/.append style={unbreakable}}

\makeatletter
\renewcommand{\DDJ@titleblock}{%
  \DDJ@masthead
  \vspace{0.7em}
  \begin{center}
    {\fontsize{15.5}{19}\selectfont\bfseries\color{DDInk}\DDJTitle\par}
    \vspace{0.7em}
    {\large\bfseries\color{DDInk}Zinia Sultana Joti, Dibakar
      Datta\textsuperscript{\,*}\par}
    \vspace{0.3em}
    {\small\color{DDInk}Department of Mechanical and Industrial Engineering\\
      New Jersey Institute of Technology (NJIT), Newark, NJ 07102, USA\par}
    \vspace{0.25em}
    {\small\textsuperscript{*}\,Corresponding author:
      \href{mailto:ddlab@njit.edu}{ddlab@njit.edu}\par}
    \vspace{0.3em}
    {\footnotesize\sffamily\color{DDMastheadText}\DDJDate\par}
  \end{center}
  \vspace{0.3em}
  \DDJ@abstractpanel
  \DDJ@highlightspanel
  \DDJ@summarypanel
  \ifdefempty{\DDJGraphicalAbstract}{}{\DDJGraphicalAbstract}
  \vspace{0.35em}}
\makeatother

\labname{Dibakar Datta Laboratory}
\labshortname{DDLab}
\institutionshort{NJIT}

\labwebsite[https://dibakardatta.net/]{www.dibakardatta.net}

\labcodeurl{https://dibakardatta.net/code/}

\citationauthors{D. Datta \emph{et al.}}

\manuscripttype{Research Article}
\venue{Preprint}
\preprintid{}
\manuscriptversion{}

\title{An Automated Multi-Source Framework for Constructing Domain-Specific
       Literature Corpora for AI-Driven Knowledge Extraction}
\shorttitle{Multi-source construction of literature corpora}

\DDAuthor{Zinia Sultana Joti}{a}
\DDAuthor{Dibakar Datta}{a,*}
\citationauthors{Z. S. Joti and D. Datta}
\citationyear{2026}

\DDAffiliation{a}{Department of Mechanical and Industrial Engineering, New Jersey
  Institute of Technology (NJIT), Newark, NJ 07102, USA}

\correspondence{\href{mailto:ddlab@njit.edu}{ddlab@njit.edu}}
\date{\today}

\paperabstract{%
Literature-grounded AI systems, from retrieval-augmented generation to automated
database curation, can use only the papers that their acquisition stage
collects, yet that stage is rarely specified or measured. We present an open,
modular pipeline that builds a domain-specific full-text corpus and reports a
measurable quantity at every stage. Anchored queries from ten template families
are issued to Crossref, arXiv, PubMed and OpenAlex; the records are
deduplicated, scored by a transparent domain-weighted lexical function, and
passed to a cascading resolver that tries five kinds of open-access location
until a valid PDF is obtained. Applied to nanoparticle--membrane interaction in cancer drug delivery with 500 queries
per source, the pipeline reduced \num{42918} raw records to \num{5863} relevant
records and \num{1229} validated PDFs. The sources were complementary:
\SI{95}{\percent} of the relevant records came from one source only, and no
source supplied more than \SI{41}{\percent} of them. The acquisition yield of
\SI{21.0}{\percent} factorises into URL coverage (\SI{53.2}{\percent}) and
download success (\SI{39.4}{\percent}); outside arXiv the download success was
close to \SI{30}{\percent} for every source, so coverage set the differences
between sources. The yield fell with relevance, from \SI{23}{\percent} in the
weakest score band to \SI{14}{\percent} in the strongest. Of 100 hand-labelled
records at the maximum score, 93 were relevant (\SI{95}{\percent} Wilson
interval 0.86--0.97). A cross-check on electro-optic materials, with only the
vocabulary pack replaced, raised the yield to \SI{37.3}{\percent}, mainly
because more of that literature is on arXiv. The domain enters only through
this pack, so the approach is domain agnostic and can be applied to any field,
within science and beyond it.}

\highlights{%
\begin{itemize}[leftmargin=1.2em, itemsep=0.15em, topsep=0.1em]
  \item A four-source, resumable pipeline turns a domain vocabulary into a
        ranked, deduplicated and provenance-logged PDF corpus.
  \item The sources are complementary: \SI{95}{\percent} of relevant records
        come from one source only, and no source supplies more than
        \SI{41}{\percent}.
  \item Acquisition yield factorises as $\eta=\phi\,\psi$; outside arXiv,
        download success is near \SI{30}{\percent}, so URL coverage decides
        which source contributes full text.
  \item The most relevant records are the least likely to be acquired as full
        text.
\end{itemize}}

\plainsummary{%
AI tools that read the scientific literature can only learn from the papers
they are given. We built software that searches four scholarly databases,
removes duplicates, ranks what it finds by topic relevance, and downloads the
papers that are freely available. Tested on nanoparticle drug-delivery
research, each database found papers that the others missed, and the main
bottleneck was obtaining the full text of relevant papers, most of which are
not freely downloadable. A second test on electro-optic materials needed only
a new list of topic words, so the same software can serve other fields, in
science and beyond.}

\begin{document}
\maketitle

\section{Introduction}
\label{sec:intro}

Artificial intelligence now enters every stage of research, from machine-learned
pattern recognition and property prediction to large language models (LLMs)
that automate multi-step workflows. Machine-learning models, however, depend on
large and structured datasets. Materials science has curated resources such as
the Materials Project~\cite{Jain2013} and the Inorganic Crystal Structure
Database~\cite{Bergerhoff1983ICSD}, but many applied domains have nothing
comparable. The scientific literature itself doubles roughly every 17
years~\cite{bornmann_growth_2021} and is scattered across papers that differ in
terminology and reporting conventions, which makes manual curation slow and
incomplete.

Nanoparticles for cancer drug delivery show the problem clearly
(\cref{fig:motivation}). A nanoparticle carrier is defined by many coupled
design parameters: its size, shape, surface charge and surface chemistry, the
material of its core and shell, its drug loading and release, and its
mechanical stiffness~\cite{albanese2012effect, blanco2015principles}. Each
parameter changes how the particle behaves at each biological barrier: clearance
from the blood by phagocytes, accumulation in the tumour, penetration into the
tissue and uptake by the target cells. The barriers are severe. A
meta-analysis of published studies found that a median of only
\SI{0.7}{\percent} of the injected dose reaches a solid
tumour~\cite{wilhelm2016analysis}. Mechanical properties such as elasticity
and Young's modulus affect circulation, tumour penetration and cellular
uptake, yet they are much less studied than size and
shape~\cite{anselmo2017impact, hui2019role}. The measurements that would guide
the design of a better carrier therefore exist, but they are spread over
thousands of papers in medicine, chemistry, materials science and mechanics.
Curated nanomaterial databases help, but they remain small:
\citet{yan2020construction} assembled 705 nanomaterials with up to six
physicochemical properties each. Data on nanoparticle mechanics, membrane
interaction and uptake efficiency remain locked in unstructured text.

\begin{DDWideFigure}[tbp]
  \centering
\begin{tikzpicture}[
    x=1mm, y=1mm,
    plab/.style={font=\scriptsize\bfseries, text=DDNavy, anchor=north west, inner sep=0pt},
    ptitle/.style={font=\scriptsize\bfseries, text=DDNavy, anchor=north, inner sep=0pt},
    call/.style={font=\tiny, text=DDInk, align=left, inner sep=1pt},
    lead/.style={draw=DDGray, line width=0.3pt},
    stage/.style={draw=DDNavy!45, fill=DDLight, rounded corners=1.5pt, line width=0.4pt},
    stagelab/.style={font=\tiny\bfseries, text=DDNavy, align=center, inner sep=0pt},
    barrier/.style={font=\tiny, text=DDRed, align=center, text width=17mm, inner sep=0pt},
    np/.style={circle, fill=DDTeal, inner sep=0pt, minimum size=1.3mm},
    rbc/.style={ellipse, fill=DDRed!45, inner sep=0pt, minimum width=3.2mm, minimum height=1.6mm},
    cell/.style={circle, draw=DDIndigo!60, fill=DDIndigo!10, line width=0.35pt, inner sep=0pt},
    flowbox/.style={rounded corners=1.5pt, line width=0.45pt, font=\tiny, align=center,
                    text width=27mm, inner sep=1.6pt, minimum height=7.5mm},
  ]
  \foreach \xa/\xb in {0/47, 50/127, 130/166} {
    \draw[DDRule, line width=0.4pt, rounded corners=2pt] (\xa,0) rectangle (\xb,62);
  }
  \node[plab] at (1.5,60.5) {a};
  \node[plab] at (51.5,60.5) {b};
  \node[plab] at (131.5,60.5) {c};
  \node[ptitle] at (23.5,60.5) {Design parameters};
  \node[ptitle] at (88.5,60.5) {Barriers on the way to the target};
  \node[ptitle] at (148,60.5) {The data problem};

  \begin{scope}[shift={(22,35)}]
    \foreach \a in {0,30,...,330} {
      \draw[DDGreen!80, line width=0.45pt] (\a:10.6) -- (\a:13.4);
    }
    \foreach \a in {15,75,...,315} {
      \draw[DDIndigo!80, line width=0.45pt] (\a:10.6) -- (\a:13.0);
      \fill[DDIndigo!80] (\a:13.6) circle (0.65);
    }
    \fill[DDTeal!35] (0,0) circle (10.6);
    \fill[DDOrange!18] (0,0) circle (8.2);
    \draw[DDTeal!80, line width=0.45pt] (0,0) circle (10.6);
    \draw[DDTeal!80, line width=0.3pt] (0,0) circle (8.2);
    \foreach \p in {(-3.5,2.5),(1.2,4.6),(4.2,0.8),(-0.6,-0.4),(-4.4,-2.6),
                    (2.4,-3.8),(-1.8,-5.4),(5.2,-3.0),(-5.6,1.0),(1.6,1.8)} {
      \fill[DDOrange] \p circle (0.75);
    }
    \foreach \a in {50,140,230,320} {
      \node[font=\tiny\bfseries, text=DDNavy, inner sep=0pt] at (\a:9.4) {$+$};
    }
    \foreach \a in {95,185,275,5} {
      \node[font=\tiny\bfseries, text=DDRed, inner sep=0pt] at (\a:9.4) {$-$};
    }
    \draw[DDInk, line width=0.35pt, <->, >={Stealth[length=1.3mm,width=1mm]}]
      (-10.6,-17.0) -- (10.6,-17.0);
    \draw[DDGray, line width=0.25pt] (-10.6,-15.6) -- (-10.6,-18.2) (10.6,-15.6) -- (10.6,-18.2);
    \node[call, anchor=north] at (0,-17.6) {size $d$};
  \end{scope}
  \draw[lead] (24,37) -- (37,50);
  \node[call, anchor=south west] at (34.5,49.6) {drug payload,\\loading, release};
  \draw[lead] (13.5,42) -- (6,52);
  \node[call, anchor=south] at (8,51.6) {shell material:\\lipid, polymer,\\silica};
  \draw[lead] (34.4,30) -- (39.5,24);
  \node[call, anchor=north] at (41.5,24.2) {ligands,\\PEG};
  \draw[lead] (13.6,29) -- (7.5,22.5);
  \node[call, anchor=north] at (7,22.7) {surface\\charge $\zeta$};
  \node[call, anchor=west] at (2,11.5) {shape};
  \fill[DDTeal!55] (17,11.5) circle (1.5);
  \fill[DDTeal!55, rounded corners=1.2pt] (21,10.3) rectangle (26.6,12.7);
  \fill[DDTeal!55] (31,11.5) ellipse (2.6 and 0.9);
  \node[call, anchor=west] at (2,4.5) {stiffness $E$};
  \fill[DDOrange!45] (20,4.5) ellipse (2.5 and 1.1);
  \fill[DDOrange!45] (31,4.5) circle (1.5);
  \foreach \x/\h in {20/1.1, 31/1.5} {
    \draw[DDInk, line width=0.3pt, ->, >={Stealth[length=0.9mm,width=0.8mm]}] (\x,4.5+\h+1.6) -- (\x,4.5+\h+0.3);
    \draw[DDInk, line width=0.3pt, ->, >={Stealth[length=0.9mm,width=0.8mm]}] (\x,4.5-\h-1.6) -- (\x,4.5-\h-0.3);
  }
  \node[call, anchor=west] at (23,4.5) {soft};
  \node[call, anchor=west] at (33,4.5) {stiff};

  \begin{scope}[yshift=5mm]
  \foreach \i/\x in {1/52, 2/71, 3/90, 4/109} {
    \draw[stage] (\x,24) rectangle ++(17,26);
  }
  \node[stagelab] at (60.5,46.8) {1\enspace Blood\\[-1pt]circulation};
  \node[stagelab] at (79.5,46.8) {2\enspace Tumour\\[-1pt]accumulation};
  \node[stagelab] at (98.5,46.8) {3\enspace Tissue\\[-1pt]penetration};
  \node[stagelab] at (117.5,46.8) {4\enspace Cellular\\[-1pt]uptake};
  \draw[DDRed!60, line width=0.5pt] (53,40) -- (68,40) (53,31) -- (68,31);
  \node[rbc] at (56,37.5) {}; \node[rbc] at (62.5,34) {}; \node[rbc] at (65.5,37.8) {};
  \node[np] at (59,36.6) {}; \node[np] at (55.5,33.5) {}; \node[np] at (64,32.6) {};
  \node[np] at (60.5,32.2) {};
  \fill[DDGold!35] (60.5,27.4) ellipse (6.6 and 2.3);
  \node[np] at (55.6,27.4) {}; \node[np] at (57.3,26.6) {};
  \node[font=\tiny, text=DDGold!50!black, inner sep=0pt] at (61.6,27.4) {phagocyte};
  \draw[DDRed!60, line width=0.5pt] (72,40) -- (77,40) (79.5,40) -- (83,40) (85.5,40) -- (87,40);
  \draw[DDRed!60, line width=0.5pt] (72,35) -- (87,35);
  \node[np] at (74.5,37.5) {}; \node[np] at (80.5,37.3) {}; \node[np] at (84,37.8) {};
  \node[np] at (78.3,42.0) {}; \node[np] at (84.4,42.6) {};
  \draw[DDTeal, line width=0.3pt, ->, >={Stealth[length=0.9mm,width=0.8mm]}] (78.2,38.5) -- (78.2,41.2);
  \foreach \p in {(74,29),(79,28),(84,29.5),(76.5,26),(82,26)} {\node[cell, minimum size=3.6mm] at \p {};}
  \foreach \p in {(95,31),(99,30),(103,31.5),(93,35.5),(97,35),(101,35.5),(105,35.8),
                  (95,39.5),(99,39.5),(103,40)} {\node[cell, minimum size=3.9mm] at \p {};}
  \node[np] at (91.6,30) {}; \node[np] at (91.8,39.5) {}; \node[np] at (106.5,32) {};
  \node[np] at (91.2,34.4) {}; \node[np] at (97,32.9) {};
  \draw[DDIndigo!70, line width=0.6pt]
    (110,37) -- (114.2,37) .. controls (115.2,37) and (115.0,33.2) .. (117.5,33.2)
    .. controls (120.0,33.2) and (119.8,37) .. (120.8,37) -- (125,37);
  \fill[DDIndigo!8] (110,37) -- (114.2,37) .. controls (115.2,37) and (115.0,33.2) .. (117.5,33.2)
    .. controls (120.0,33.2) and (119.8,37) .. (120.8,37) -- (125,37) -- (125,25) -- (110,25) -- cycle;
  \node[circle, fill=DDTeal, inner sep=0pt, minimum size=3.4mm] at (117.5,35.7) {};
  \node[circle, draw=DDIndigo!60, fill=white, inner sep=0pt, minimum size=3.3mm] at (114.0,28.6) {};
  \node[np, minimum size=2.2mm] at (114.0,28.6) {};
  \node[font=\tiny, text=DDIndigo, inner sep=0pt] at (121.8,27.6) {cell};
  \foreach \x in {69, 88, 107} {
    \draw[ddflow] (\x,37) -- ++(2,0);
  }
  \node[barrier, anchor=north] at (60.5,22.6) {immune clearance\\by phagocytes};
  \node[barrier, anchor=north] at (79.5,22.6) {under \SI{1}{\percent} of the dose\\reaches the tumour};
  \node[barrier, anchor=north] at (98.5,22.6) {dense matrix,\\high interstitial\\pressure};
  \node[barrier, anchor=north] at (117.5,22.6) {membrane\\wrapping,\\endocytosis};
  \end{scope}
  \node[font=\tiny\itshape, text=DDMeta, align=center, text width=72mm, anchor=south]
    at (88.5,6) {Every step depends on the parameters in (a), and the evidence
    is spread over many papers, journals and terms.};

  \foreach \k in {0,...,5} {
    \pgfmathsetmacro{\dx}{mod(\k,3)*8.5}
    \pgfmathsetmacro{\dy}{int(\k/3)*-1.6}
    \begin{scope}[shift={(136.5+\dx,49.5+\dy)}]
      \fill[white] (0,0) rectangle (6,7.5);
      \draw[DDGray, line width=0.3pt] (0,0) -- (0,7.5) -- (4.6,7.5) -- (6,6.1) -- (6,0) -- cycle;
      \foreach \yy in {1.6,2.8,4.0,5.2} {\draw[DDRule, line width=0.4pt] (0.9,\yy) -- (5.1,\yy);}
    \end{scope}
  }
  \node[call, anchor=north, align=center] at (148,46.6) {papers in many venues,\\with varied terminology};
  \node[flowbox, draw=DDNavy!60, fill=DDNavy!6] (cc) at (148,33) {\textbf{Corpus construction}\\(this work)};
  \node[flowbox, draw=DDTeal!60, fill=DDTeal!5] (kx) at (148,21.5) {Knowledge extraction\\into an AI-ready database};
  \node[flowbox, draw=DDGold!75, fill=DDGold!8] (ai) at (148,10) {AI-driven nanoparticle\\design and discovery};
  \draw[ddflow] (148,40.3) -- (cc.north);
  \draw[ddflow] (cc) -- (kx);
  \draw[ddflow] (kx) -- (ai);
\end{tikzpicture}
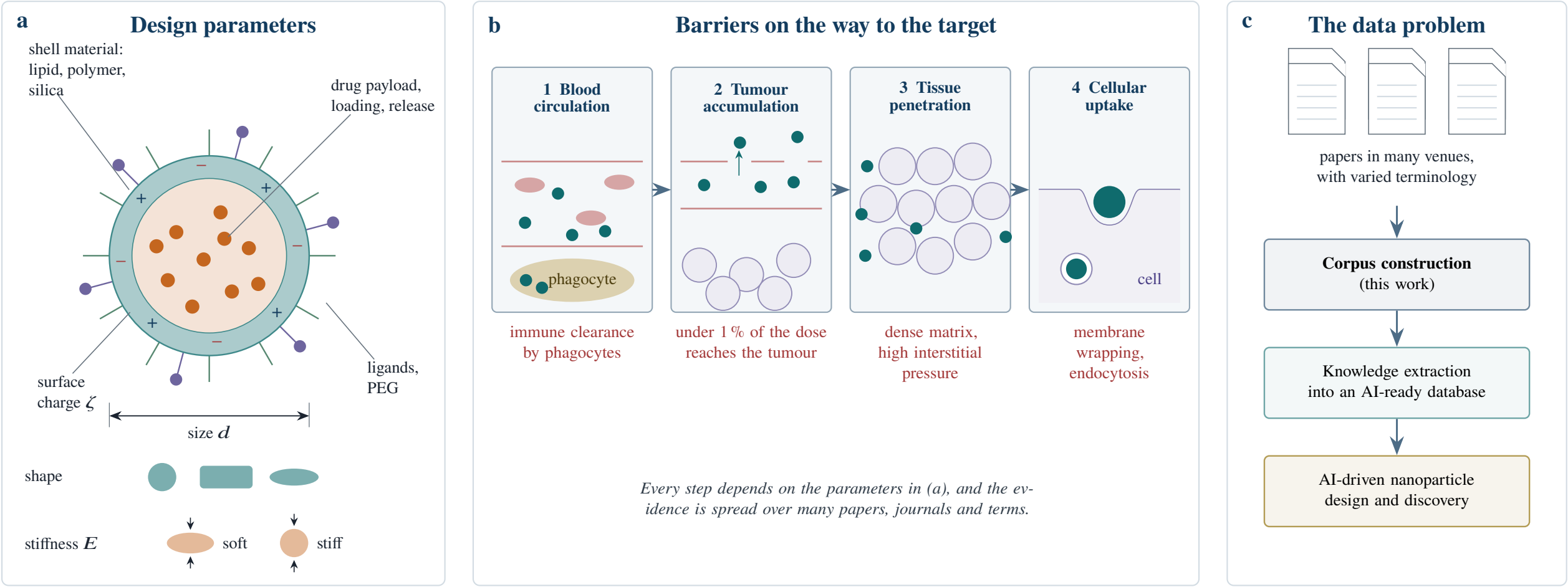
  \caption{Why the nanoparticle drug-delivery literature needs automated
  mining. (a) Design parameters of a drug-delivery nanoparticle: size $d$,
  shape, stiffness $E$ (Young's modulus), surface charge $\zeta$ (zeta
  potential), surface ligands and poly(ethylene glycol) (PEG) chains, shell
  material and drug payload~\cite{albanese2012effect, blanco2015principles,
  hui2019role}. (b) The barriers a particle meets between injection and the
  target cell; a median of \SI{0.7}{\percent} of the injected dose reaches a
  solid tumour~\cite{wilhelm2016analysis}. (c) The data that link (a) to (b)
  are spread over a large and varied literature. This paper addresses the first
  step of the chain: building the corpus from which a database, and then
  AI-driven design, can be derived.}
  \label{fig:motivation}
\end{DDWideFigure}

\citet{datta2026autonomous} proposed an autonomous framework that converts the
literature into an AI-ready knowledge base in three steps: (i) literature
acquisition, (ii) knowledge extraction, and (iii) data fusion and
harmonisation. The first step fixes what every later step can see. A paper that
is not acquired cannot be summarised, extracted, or cited, and no downstream
model can recover it.

LLMs handle long inputs and summarise large documents
well~\cite{zhao_survey_2026}, and they have been used to delegate relevance
screening and study selection in systematic reviews under human
supervision~\cite{brincoveanu_augmenting_2026}. They also hallucinate references
and answer from static training data~\cite{tang_large_2025}.
Retrieval-augmented generation (RAG)~\cite{lewis_retrieval-augmented_2020}
addresses this by grounding generation in retrieved documents, and a series of
scientific RAG systems now answer questions, summarise and recommend
literature~\cite{lala_paperqa_2023, asai_openscholar_2024, li_refai_2024,
nagori_open-source_2025}. These systems are evaluated on corpora that were fixed
in advance, collected by hand, or retrieved with one query against one
database~\cite{dhakal_artificial_2025, amiri_lit2vec_2026, lala_paperqa_2023,
asai_openscholar_2024}. AutoLit, for example, derives five to ten keywords from
a seed paper with an LLM and searches arXiv alone~\cite{dhakal_artificial_2025}.
Combining LLM-generated keyword search with embedding search raised recall by
about \SI{30}{\percent} over either method alone~\cite{agarwal_litllms_2025},
which shows that the query, and not only the ranker, decides what reaches the
corpus. Coverage also differs widely between academic search
systems~\cite{gusenbauer2020academic}, so a single source sees only part of a
field.

The problem is sharpest in interdisciplinary domains such as nanoparticle
mechanics in cancer drug delivery: \emph{stiffness} and \emph{elasticity}
retrieve work on composites and coatings, while drug-delivery terms retrieve
studies that never measure a mechanical property. One ambiguous query reaches part of the
field; one database indexes part of the literature. HySemRAG~\cite{godinez_hysemrag_2025}
is the closest multi-source design: an eight-stage extract--transform--load
pipeline that harvests and deduplicates metadata from PubMed, OpenAlex and
Scopus, retrieves open-access PDFs and supports hybrid retrieval, citation
verification and gap analysis. It does not report the precision of its
acquisition stage, the yield of its PDF retrieval, or how the acquisition
behaves in a second domain.

\begin{KeyIdea}
Corpus construction is a measurable stage with its own failure modes, and it
should be reported like one. We treat it as a pipeline of explicit operators
(query generation, retrieval, deduplication, relevance thresholding and PDF
resolution) and attach a quantity to each: record retention, source overlap,
URL coverage, download success, resolver success rates, and the precision of
the highest-scored records.
\end{KeyIdea}

This paper implements and evaluates step (i) of the framework
of \citet{datta2026autonomous}. Our contributions are:
\begin{enumerate}[leftmargin=1.5em, itemsep=0.1em, topsep=0.2em]
  \item An open, resumable pipeline (\cref{fig:architecture}) that generates
        anchored queries from ten template families, retrieves metadata from
        Crossref, arXiv, PubMed and OpenAlex, merges and scores the records, and
        acquires open-access PDFs through a five-step resolver cascade with
        per-attempt provenance.
  \item A complete, code-faithful specification of the relevance function
        (\cref{eq:score,eq:bonus,eq:penalty,eq:norm}), including its gate,
        saturation and quantisation, so that the ranking can be reproduced and
        criticised.
  \item A decomposition of acquisition yield into URL coverage and download
        success (\cref{eq:yield}) that locates the bottleneck by source and by
        resolver.
  \item An evaluation on nanoparticle--membrane interaction in cancer drug
        delivery (500 queries per source) that measures how much each source
        contributes that no other source returns, where relevant records are
        lost, and how acquisition varies with relevance, together with manually
        labelled precision for the highest-scored records.
  \item A cross-check on a second, unrelated domain, electro-optic materials,
        in which only the vocabulary pack changes. It shows that the pipeline
        is domain agnostic: the domain enters only through a replaceable set
        of terms and weights.
\end{enumerate}
\Cref{sec:framework} specifies the pipeline, \cref{sec:design} the runs and
metrics, \cref{sec:results} the results, and \cref{sec:discussion} what they
show, what they leave open, and how the approach extends to other fields.

\section{Framework}
\label{sec:framework}

\subsection{Architecture and orchestration}
\label{sec:architecture}

The pipeline is a set of ten Python modules (M1--M10, \cref{tab:modules})
coordinated by a pipeline manager (M9). It runs in four
stages (\cref{fig:architecture}): \Term{plan} the queries, \Term{retrieve}
metadata, \Term{curate} the records, and \Term{acquire and enrich} the full
text. Every intermediate result is written to a single SQLite database (M1):
query checkpoints, papers, abstracts, keywords, every PDF download attempt, and
the final labels. A run interrupted by a network failure or an exhausted API
quota resumes from its checkpoints under the same run name; completed queries
are served from the checkpoint store and existing valid PDFs are reused.
\Cref{alg:pipeline} states the order of operations, and \cref{tab:modules}
lists what each module does; the module labels are used throughout the paper.

\begin{table}[tbp]
  \caption{The ten modules of the pipeline, the stage of \cref{fig:architecture}
  in which each acts, its responsibilities, and what it writes. All persistent
  state lives in one SQLite database per run.}
  \label{tab:modules}
  \centering\small
  \begin{tabularx}{\linewidth}{@{}l l Y Y@{}}
    \toprule
    \DDHeadRow
    \DDHead{Module} & \DDHead{Stage} & \DDHead{Responsibility} & \DDHead{Writes} \\
    \midrule
    M1 & all        & SQLite schema, normalised DOI and title keys, query checkpoints, download-attempt log, exports & \Code{papers}, \Code{abstracts}, \Code{keywords}, \Code{query\_checkpoints}, \Code{download\_attempts}, CSV \\
    M2 & plan       & Anchor and context vocabularies, ten template families, anchor gate, balanced sampling, source adaptation & generated query catalogue \\
    M3 & retrieve   & Per-source minimum interval, retry with back-off, arXiv cool-down, daily-quota deferral & failed-query log \\
    M3A--D & retrieve & Crossref, arXiv, PubMed and OpenAlex clients returning one record schema & records, PDF hints, OA locations \\
    M4 & curate     & Concept groups, weights, bonuses, penalty and normalisation of \cref{eq:score,eq:bonus,eq:penalty,eq:norm} & relevance score \\
    M5 & acquire    & Candidate list, 403 retry, PDF validation, file naming, per-attempt provenance & PDFs, attempt records \\
    M6 & enrich     & Optional embeddings and cosine-similarity search & \Code{embeddings} \\
    M7 & enrich     & DOI content negotiation with local fallback, unique citation keys & BibTeX, \Code{.bib} file \\
    M8 & enrich     & Keyword themes and optional $k$-means clusters & \Code{paper\_topics} \\
    M9 & all        & Orchestration, year validation, merging, threshold, resume & run report \\
    M10 & output    & Optional dashboard over the database & none \\
    \bottomrule
  \end{tabularx}
\end{table}

\begin{DDWideFigure}[tbp]
  \centering
\begin{tikzpicture}[
    x=1mm, y=1mm,
    box/.style={text width=21mm, minimum height=12mm, font=\scriptsize, inner sep=2.5pt},
    mod/.style={font=\tiny\sffamily\bfseries, text=DDMeta!75, inner sep=0.6pt, anchor=south east},
    lane/.style={font=\scriptsize\bfseries, text=DDNavy, align=left, anchor=west, text width=15mm},
  ]
  \foreach \y/\h in {64/18, 40/22, 16/18, -8/18} {
    \fill[DDLight] (0,\y-\h/2) rectangle (161,\y+\h/2);
  }
  \node[lane] at (1,64) {1\quad Plan\\[-1pt]{\tiny\mdseries\color{DDMeta}queries}};
  \node[lane] at (1,40) {2\quad Retrieve\\[-1pt]{\tiny\mdseries\color{DDMeta}metadata}};
  \node[lane] at (1,16) {3\quad Curate\\[-1pt]{\tiny\mdseries\color{DDMeta}records}};
  \node[lane] at (1,-8) {4\quad Acquire\\[-1pt]{\tiny\mdseries\color{DDMeta}and enrich}};

  \node[ddevidence, box] (cfg) at (32,64) {Vocabulary pack\\[-1pt]{\tiny anchors, templates, weights, themes}};
  \node[ddmethod,   box] (qg)  at (59,64) {Anchored query generation\\[-1pt]{\tiny 10 template families}};
  \node[ddmethod,   box] (smp) at (86,64) {Balanced sampler\\[-1pt]{\tiny $m$ queries per family}};
  \node[ddmethod,   box] (adp) at (113,64) {Source adaptation\\[-1pt]{\tiny PubMed Boolean clause}};
  \node[ddstructure,box] (usr) at (145,64) {User query text and run profile\\[-1pt]{\tiny years, $N_{\max}$, $\theta$}};
  \node[mod] at (cfg.north east) {M2/M4/M8};
  \node[mod] at (qg.north east)  {M2};
  \node[mod] at (smp.north east) {M2};
  \node[mod] at (adp.north east) {M2};
  \node[mod] at (usr.north east) {M9};
  \draw[ddflow] (cfg) -- (qg);
  \draw[ddflow] (qg)  -- (smp);
  \draw[ddflow] (smp) -- (adp);
  \draw[ddflow] (usr.west) -- (adp.east);

  \node[ddstructure, box] (cr) at (32,44) {Crossref\\[-1pt]{\tiny cross-publisher metadata}};
  \node[ddstructure, box] (ax) at (59,44) {arXiv\\[-1pt]{\tiny preprints, PDF links}};
  \node[ddstructure, box] (pm) at (86,44) {PubMed\\[-1pt]{\tiny biomedical index}};
  \node[ddstructure, box] (oa) at (113,44) {OpenAlex\\[-1pt]{\tiny OA locations}};
  \node[mod] at (cr.north east) {M3A};
  \node[mod] at (ax.north east) {M3B};
  \node[mod] at (pm.north east) {M3C};
  \node[mod] at (oa.north east) {M3D};
  \node[ddnode, draw=DDNavy!40, fill=white, text width=104mm, minimum height=5mm,
        font=\tiny, inner sep=1.5pt] (rl) at (72.5,32.5)
        {Source-aware throttling, retry with back-off, quota deferral, per-query checkpoint (M3, M1)};
  \node[ddevidence, box, minimum height=12mm] (ck) at (145,44) {Query checkpoints\\[-1pt]{\tiny cached results, failed queries}};
  \node[mod] at (ck.north east) {M1};
  \coordinate (busA) at (72.5,54.5);
  \draw[DDNavy!75, line width=0.55pt] (adp.south) |- (busA);
  \draw[DDNavy!75, line width=0.55pt] (32,54.5) -- (113,54.5);
  \foreach \n in {cr,ax,pm,oa} { \draw[ddflow] (\n.north |- busA) -- (\n.north); }
  \draw[ddreturn] (ck.west) -- node[ddedgelabel, above, fill=DDLight]{resume} (oa.east);

  \node[ddmethod,  box] (yr)  at (32,16) {Year-window validation\\[-1pt]{\tiny $y_0\le y\le y_1$}};
  \node[ddmethod,  box] (dd)  at (59,16) {Merge and deduplicate\\[-1pt]{\tiny key $\kappa(r)$, \cref{eq:key}}};
  \node[ddmethod,  box] (rk)  at (86,16) {Relevance score\\[-1pt]{\tiny $R(p)$, \cref{eq:score}}};
  \node[dddecision,box] (gt)  at (113,16) {Relevance threshold\\[-1pt]{\tiny $R(p)\ge\theta$}};
  \node[ddevidence,box] (db)  at (145,16) {SQLite corpus\\[-1pt]{\tiny papers, abstracts, attempts}};
  \node[mod] at (yr.north east) {M9};
  \node[mod] at (dd.north east) {M9/M1};
  \node[mod] at (rk.north east) {M4};
  \node[mod] at (db.north east) {M1};
  \coordinate (busB) at (32,27.5);
  \coordinate (busC) at (0,30.5);
  \draw[DDNavy!75, line width=0.55pt] (32,27.5) -- (113,27.5);
  \foreach \n in {cr,ax,pm,oa} { \draw[DDNavy!75, line width=0.55pt] (\n.south) -- (\n.south |- rl.north); \draw[DDNavy!75, line width=0.55pt] (\n.south |- rl.south) -- (\n.south |- busB); }
  \draw[ddflow] (32,27.5) -- (yr.north);
  \draw[ddflow] (yr) -- (dd);
  \draw[ddflow] (dd) -- (rk);
  \draw[ddflow] (rk) -- (gt);
  \draw[ddgate] (gt) -- node[ddedgelabel, above, fill=DDLight]{keep} (db);
  \node[ddcontrol, text width=17mm, minimum height=5mm, font=\tiny, inner sep=1.5pt] (ex) at (113,4.3) {excluded, logged};
  \draw[ddreject] (gt.south) -- (ex.north);

  \node[ddmethod,  box] (pdf) at (145,-8) {Cascading PDF resolver\\[-1pt]{\tiny \cref{fig:cascade}}};
  \node[ddmethod,  box] (bib) at (113,-8) {BibTeX export\\[-1pt]{\tiny DOI negotiation, local fallback}};
  \node[ddmethod,  box] (top) at (86,-8) {Thematic labels\\[-1pt]{\tiny keyword or $k$-means}};
  \node[ddmethod,  box, dashed] (emb) at (59,-8) {Embeddings (optional)\\[-1pt]{\tiny $\mathbf{e}_p\in\Reals^{3072}$}};
  \node[ddresult,  box] (out) at (32,-8) {Corpus outputs\\[-1pt]{\tiny PDFs, CSV, \texttt{.bib}, analytics}};
  \node[mod] at (pdf.north east) {M5};
  \node[mod] at (bib.north east) {M7};
  \node[mod] at (top.north east) {M8};
  \node[mod] at (emb.north east) {M6};
  \node[mod] at (out.north east) {M10};
  \draw[ddflow] (db) -- (pdf);
  \draw[ddflow] (pdf) -- (bib);
  \draw[ddflow] (bib) -- (top);
  \draw[ddflow] (top) -- (emb);
  \draw[ddflow] (emb) -- (out);
  \draw[ddreturn] (pdf.east) -- ++(2.2,0) |- (db.east);

  \draw[DDNavy!60, line width=0.5pt, rounded corners=1pt, fill=DDNavy!6]
        (17,75) rectangle (161,79.5);
  \node[font=\scriptsize, text=DDNavy, anchor=west] at (18,77.25)
     {\textbf{M9 pipeline manager}\enspace orders the stages, writes every intermediate to SQLite, and resumes an interrupted run from its checkpoints};
\end{tikzpicture}
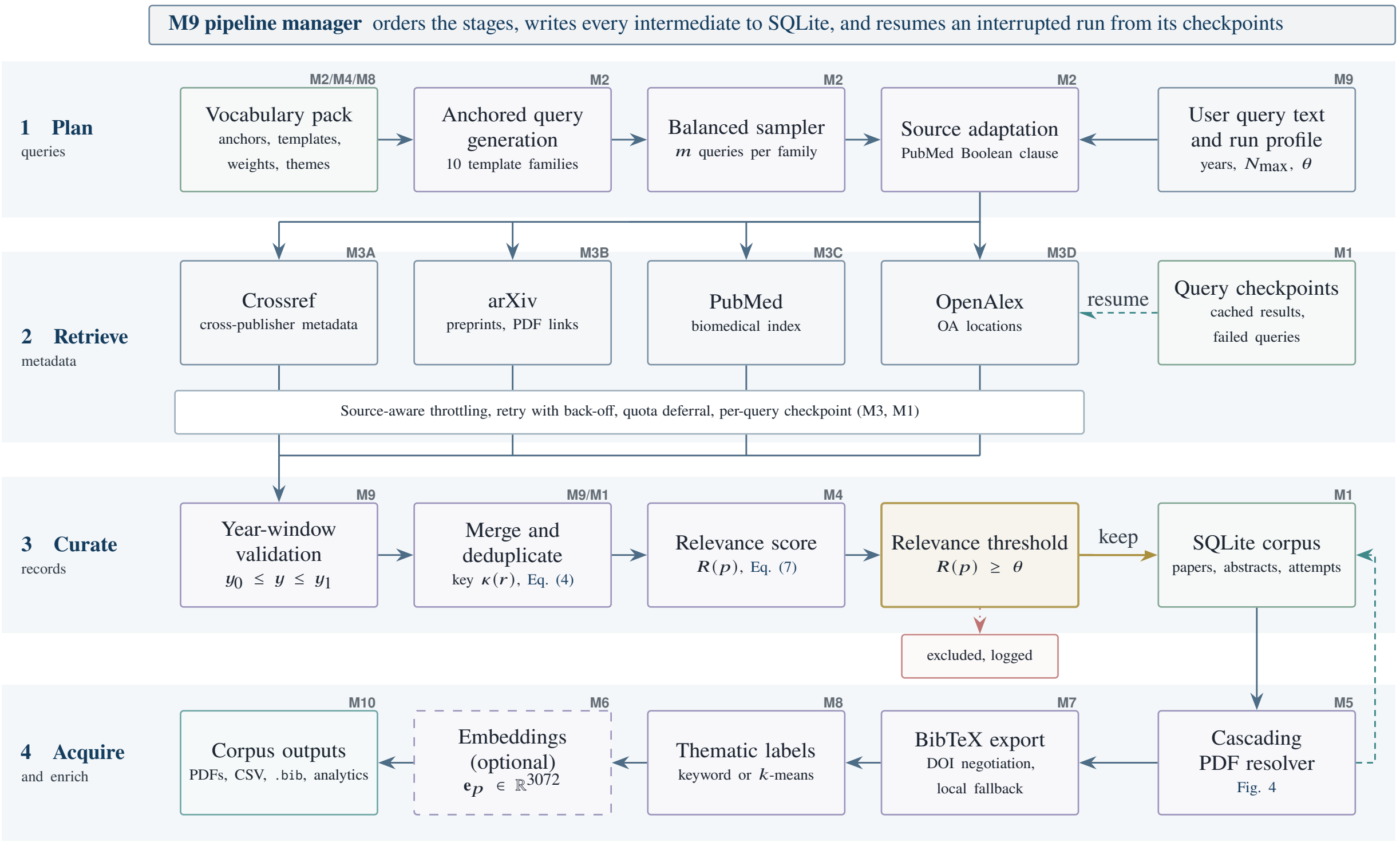
  \caption{Architecture of the corpus-construction pipeline. Each stage is a
  lane; module numbers sit above the top right corner of each node and are
  described in \cref{tab:modules}. Node colour
  follows the house vocabulary: green for configuration and stores, indigo for
  methods, navy for structure and sources, gold for the decision point, teal for
  outputs, red for rejection. Solid edges carry records forward; dashed edges
  return state (cached query results on resume, download outcomes to the
  corpus). The same code serves another domain when the vocabulary pack
  (top left) is replaced.}
  \label{fig:architecture}
\end{DDWideFigure}

\begin{DDAlgorithm}[tbp]{Corpus construction with resume (M9)}{alg:pipeline}
\Require Vocabulary pack $\mathcal{V}$; user query $q_0$; year window
         $[y_0,y_1]$; queries per source $Q$; records per query $N_{\max}$;
         relevance threshold $\theta$
\Ensure SQLite corpus $\mathcal{D}$, validated PDFs, BibTeX file, theme labels
\Stage{Plan}
\State $\{\mathcal{Q}_c\}_{c=1}^{10} \coloneqq$ \textsc{Generate}$(\mathcal{V})$;
       prepend $q_0$ to the mixed family \Comment{\cref{eq:anchor,eq:family}}
\State $\mathcal{B} \coloneqq$ \textsc{Sample}$(\{\mathcal{Q}_c\}, m=Q/10)$
       \Comment{\cref{eq:sample}}
\Stage{Retrieve}
\ForAll{source $s\in(\text{Crossref},\text{arXiv},\text{PubMed},\text{OpenAlex})$}
  \ForAll{$q\in\mathcal{B}_s$}
    \If{a completed checkpoint exists for $(s,q,y_0,y_1,N_{\max})$}
      \State load its cached records \Comment{resume}
    \Else
      \State query $s$ under its rate limit; store records or mark $q$ failed
    \EndIf
  \EndFor
\EndFor
\Stage{Curate}
\State keep records with a parseable year in $[y_0,y_1]$
\State merge records sharing the key $\kappa(r)$ \Comment{\cref{eq:key}}
\ForAll{unique record $p$}
  \State compute $R(p)$ \Comment{\cref{eq:norm}}
  \If{$R(p)\ge\theta$} \State insert or update $p$ in $\mathcal{D}$ \EndIf
\EndFor
\Stage{Acquire and enrich}
\State resolve PDFs for every retained record \Comment{\cref{fig:cascade}}
\State optional embeddings (M6); BibTeX (M7); theme labels (M8); exports
\end{DDAlgorithm}

\subsection{Anchored query generation}
\label{sec:queries}

A single keyword list either misses the vocabulary of a subfield or admits
records from unrelated fields that share a term. The query engine (M2)
therefore builds queries from two kinds of vocabulary
(\cref{tab:vocab,fig:queries}). \Term{Anchor families} define the domain:
nanoparticle ($\mathcal{A}_N$, 33 terms), membrane and uptake ($\mathcal{A}_M$,
29) and drug delivery ($\mathcal{A}_D$, 17). \Term{Context vocabularies} add
the aspect of interest: mechanics, interaction, design, simulation, experiment,
and AI/ML (11--23 terms each). A context term is never used alone. Every query
must contain at least one anchor term. With $F(q)$ the set of anchor families
present in a query $q$,
\begin{equation}\label{eq:anchor}
  F(q)=\bigl\{f\in\{N,M,D\} : \exists\,a\in\mathcal{A}_f,\; a \sqsubseteq q\bigr\},
  \qquad q \text{ is kept if and only if } F(q)\neq\varnothing ,
\end{equation}
where $a\sqsubseteq q$ means that $a$ occurs in $q$ as a case-insensitive
substring.

\begin{table}[tbp]
  \caption{Anchor families and context vocabularies for the nanoparticle--membrane
  domain, with term counts and examples. The full lists are in module M2.}
  \label{tab:vocab}
  \centering\small
  \begin{tabularx}{\linewidth}{@{}l l c Y@{}}
    \toprule
    \DDHeadRow
    \DDHead{Type} & \DDHead{Vocabulary} & \DDHead{Terms} & \DDHead{Example terms} \\
    \midrule
    Anchor  & Nanoparticle $\mathcal{A}_N$   & 33 & nanoparticle, nanocarrier, liposome, lipid nanoparticle, polymer--lipid hybrid nanoparticle \\
            & Membrane, uptake $\mathcal{A}_M$ & 29 & cell membrane, lipid bilayer, endocytosis, membrane wrapping, cellular uptake \\
            & Drug delivery $\mathcal{A}_D$ & 17 & drug delivery, tumor targeting, tumor penetration, controlled drug release, biodistribution \\
    \midrule
    Context & Mechanics   & 23 & mechanical properties, elasticity, stiffness, Young's modulus, bending rigidity \\
            & Interaction & 21 & binding affinity, dissociation constant, adhesion energy, potential of mean force \\
            & Design      & 16 & particle size, aspect ratio, zeta potential, PEGylation, surface functionalization \\
            & Simulation  & 17 & molecular dynamics, dissipative particle dynamics, Martini force field, umbrella sampling \\
            & Experiment  & 16 & atomic force microscopy, nanoindentation, dynamic light scattering, flow cytometry \\
            & AI and ML   & 11 & machine learning, graph neural network, Bayesian optimization, formulation optimization \\
    \bottomrule
  \end{tabularx}
\end{table}

The vocabularies are crossed through ten template families $\mathcal{Q}_c$
(\cref{tab:families}). A family is the set of strings produced by one template
$\tau_c$ over its vocabulary slots,
\begin{equation}\label{eq:family}
  \mathcal{Q}_c=\Bigl\{\,\tau_c(t_1,\dots,t_{r_c}) :
      t_i\in\mathcal{V}_{c,i}\Bigr\},\qquad
  |\mathcal{Q}_c|\le\prod_{i=1}^{r_c}|\mathcal{V}_{c,i}| ,
\end{equation}
where $r_c$ is the number of vocabulary slots of template $\tau_c$,
$\mathcal{V}_{c,i}$ is the vocabulary that fills slot $i$ (an anchor family, a
context vocabulary or a list of suffixes), and $t_i$ is a term drawn from it.
Equality holds unless case-insensitive duplicates are removed. For example, the
mechanics template $a_N\,v_{\mathrm{mech}}\,a_M\,s$ with the suffix
$s=$ \textit{cellular uptake} produces \textit{nanoparticle stiffness lipid
bilayer cellular uptake}. In the standard mode the families hold \num{151393}
anchored queries, from 64 in the experiment family to \num{88044} in the
mechanics family. The user's own query text is placed first in the mixed
family, which then holds 121 queries.

\begin{table}[tbp]
  \caption{Template families and their sizes in the standard generation mode.
  $s$ denotes a family-specific suffix drawn from a short fixed list.}
  \label{tab:families}
  \centering\small
  \begin{tabular}{@{}r l l S[table-format=5.0]@{}}
    \toprule
    \DDHeadRow
    \DDHead{$c$} & \DDHead{Family} & \DDHead{Template $\tau_c$} & {\DDHead{$|\mathcal{Q}_c|$}} \\
    \midrule
     1 & NP--membrane            & $a_N\,a_M$                                        &   957 \\
     2 & NP--drug delivery       & $a_N\,a_D$                                        &   561 \\
     3 & NP--membrane--delivery  & $a_N\,a_M\,a_D$                                   & 16269 \\
     4 & Interaction             & $a_N\,a_M\,v_{\mathrm{int}}$                      & 20097 \\
     5 & Mechanics               & $a_N\,v_{\mathrm{mech}}\,a_M\,s$, 4 suffixes      & 88044 \\
     6 & Design by simulation    & $v_{\mathrm{sim}}\,a_N\,v_{\mathrm{des}}\,s$, 2 suffixes & 17952 \\
     7 & Experiment              & $v_{\mathrm{exp}}$ \textit{nanoparticle} $s$, 4 suffixes &    64 \\
     8 & AI and ML               & $v_{\mathrm{AI}}\,a_N\,s$ or $v_{\mathrm{AI}}\,a_N\,v_{\mathrm{des}}\,s$ &  7260 \\
     9 & Uptake pathway          & 20 curated, plus 10 pathways $\times$ 5 contexts  &    69 \\
    10 & Mixed                   & capped crosses (plus the user query)              &   120 \\
    \midrule
       & Total                   &                                                   & 151393 \\
    \bottomrule
  \end{tabular}
\end{table}

\begin{DDWideFigure}[tbp]
  \centering
\begin{tikzpicture}[
    x=1mm, y=1mm,
    voc/.style={text width=25mm, minimum height=6.6mm, font=\scriptsize, inner sep=1.6pt},
    fam/.style={font=\scriptsize, anchor=west, inner sep=0.8pt, text=DDInk},
    src/.style={ddstructure, text width=28mm, font=\scriptsize, minimum height=8mm, inner sep=1.8pt, align=left},
    cnt/.style={font=\tiny, text=DDMeta},
  ]
  \node[ddtitle, anchor=west] at (0,41) {Anchor families};
  \node[ddstructure, voc] (aN) at (14,34) {Nanoparticle \hfill{\tiny 33}};
  \node[ddstructure, voc] (aM) at (14,26) {Membrane, uptake \hfill{\tiny 29}};
  \node[ddstructure, voc] (aD) at (14,18) {Drug delivery \hfill{\tiny 17}};

  \node[ddtitle, anchor=west] at (0,9) {Context vocabularies};
  \foreach \t/\n [count=\i] in {Mechanics/23, Interaction/21, Design/16, Simulation/17, Experiment/16, AI and ML/11} {
    \node[ddmethod, voc, minimum height=6mm] (c\i) at (14,8.5-7.2*\i) {\t \hfill{\tiny \n}};
  }

  \node[ddnode, draw=DDNavy!45, fill=white, text width=64mm, minimum height=86mm, anchor=north] (T) at (69,44) {};
  \node[ddtitle, anchor=north west] at ($(T.north west)+(1.5,-1.4)$) {Ten template families $\mathcal{Q}_c$};
  \foreach \lab/\tmpl [count=\i] in {
      {NP--membrane}/{$a_N\,a_M$},
      {NP--drug delivery}/{$a_N\,a_D$},
      {NP--membrane--delivery}/{$a_N\,a_M\,a_D$},
      {Interaction}/{$a_N\,a_M\,v_{\mathrm{int}}$},
      {Mechanics}/{$a_N\,v_{\mathrm{mech}}\,a_M\,s$},
      {Design by simulation}/{$v_{\mathrm{sim}}\,a_N\,v_{\mathrm{des}}\,s$},
      {Experiment}/{$v_{\mathrm{exp}}$ \textit{nanoparticle} $s$},
      {AI and ML}/{$v_{\mathrm{AI}}\,a_N\,s$,\enspace $v_{\mathrm{AI}}\,a_N\,v_{\mathrm{des}}\,s$},
      {Uptake pathway}/{curated, pathway $\times$ context},
      {Mixed}/{user query, capped crosses}} {
    \node[fam] at ($(T.north west)+(2,-9.5-7.0*\i+7.0)$) {\textbf{\i}\enspace\lab};
    \node[fam, text=DDIndigo] at ($(T.north west)+(34,-9.5-7.0*\i+7.0)$) {\tmpl};
  }
  \node[font=\tiny\itshape, text=DDMeta, anchor=south west, text width=64mm, align=left] at ($(T.south west)+(1.5,0.9)$)
    {$a$ anchor term,\enspace $v$ context term,\enspace $s$ fixed suffix such as \textit{cellular uptake}};

  \node[dddecision, text width=20mm, font=\scriptsize, minimum height=11mm] (g) at (117,30) {Anchor gate\\[-1pt]$F(q)\neq\varnothing$};
  \node[ddmethod, text width=20mm, font=\scriptsize, minimum height=11mm] (s) at (117,10) {Balanced sampler\\[-1pt]$m$ per family};
  \node[ddstructure, text width=20mm, font=\scriptsize, minimum height=11mm] (b) at (117,-10) {Batch $\mathcal{B}$\\[-1pt]$|\mathcal{B}|=10m$};
  \node[ddcontrol, text width=20mm, font=\scriptsize, minimum height=6mm, inner sep=1.4pt] (drop) at (117,45) {unanchored, dropped};

  \node[src] (cr) at (148.5,33) {\textbf{Crossref}\enspace $q$};
  \node[src] (ax) at (148.5,21) {\textbf{arXiv}\enspace $q$};
  \node[src] (oa) at (148.5,9)  {\textbf{OpenAlex}\enspace $q$};
  \node[src, minimum height=17mm] (pm) at (148.5,-9.5) {\textbf{PubMed}\enspace $q$ \textsc{and} (drug delivery \textsc{or} cancer \textsc{or} tumor \textsc{or} uptake \textsc{or} membrane \textsc{or} nanoparticle)};

  \foreach \n in {aN,aM,aD} { \draw[ddflow] (\n.east) -- (\n.east -| T.west); }
  \foreach \i in {1,...,6} { \draw[ddflow] (c\i.east) -- (c\i.east -| T.west); }
  \draw[ddflow] (T.east |- g) -- (g);
  \draw[ddreject] (g) -- (drop);
  \draw[ddflow] (g) -- (s);
  \draw[ddflow] (s) -- (b);
  \coordinate (bus) at (130.6,0);
  \draw[DDNavy!75, line width=0.55pt] (b.east) -- (b.east -| bus);
  \draw[DDNavy!75, line width=0.55pt] (cr.west -| bus) -- (pm.west -| bus);
  \foreach \n in {cr,ax,oa,pm} { \draw[ddflow] (\n.west -| bus) -- (\n.west); }
\end{tikzpicture}
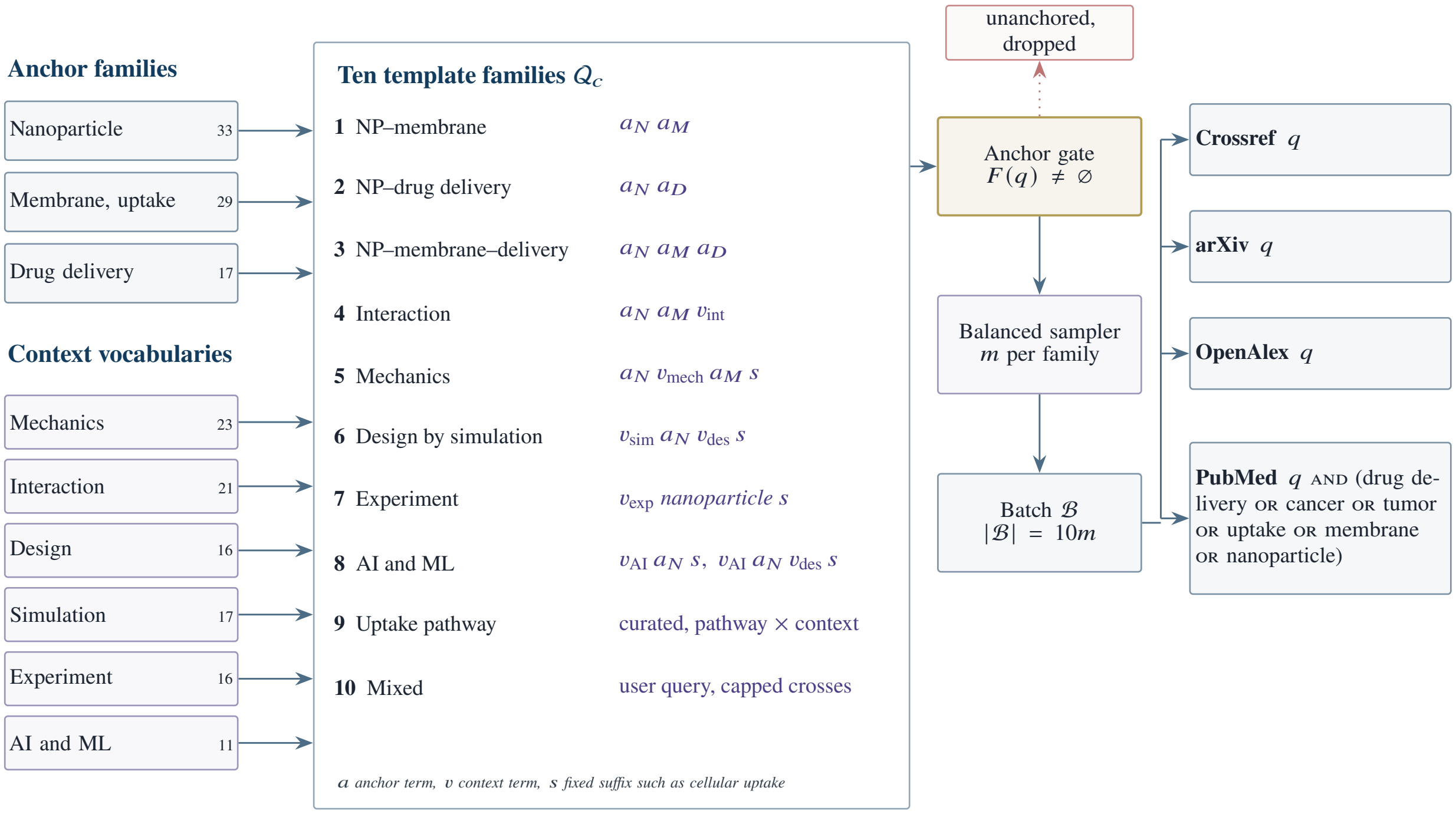
  \caption{Anchored query generation. Anchor and context vocabularies are
  crossed through ten template families; an anchor gate (\cref{eq:anchor})
  drops any string without an anchor term; a deterministic sampler draws $m$
  queries from each family (\cref{eq:sample}). In the balanced runs reported
  here every source receives the same batch $\mathcal{B}$; PubMed receives each
  query with a Boolean clause that restricts it to biomedical context.}
  \label{fig:queries}
\end{DDWideFigure}

The families differ in size by three orders of magnitude, so drawing queries
uniformly from their union would return almost only mechanics queries. The
sampler instead takes $m$ queries from every family at evenly spaced positions.
Writing $\mathcal{Q}_c[k]$ for the $k$-th query of family $c$ in generation
order ($k=0,1,\dots$),
\begin{equation}\label{eq:sample}
  \mathcal{B}_c=\Bigl\{\,\mathcal{Q}_c\bigl[\lfloor i\,|\mathcal{Q}_c|/m\rfloor\bigr]
     : i=0,\dots,m-1\Bigr\},\qquad
  \mathcal{B}=\bigcup_{c=1}^{10}\mathcal{B}_c ,
\end{equation}
which is deterministic, spans each family from its first to its last
combination, and gives $|\mathcal{B}|=10m$ whenever every family holds at least
$m$ queries. A family smaller than $m$ contributes all of its queries. The
number of queries per source is therefore $Q=10m$.

\begin{ModelingNote}[Same batch, four sources]
In the balanced runs of this paper ($Q=500$ and $Q=60$ queries per source),
Crossref, arXiv and OpenAlex receive the identical batch $\mathcal{B}$.
PubMed receives every query of $\mathcal{B}$ joined to the clause
\textit{AND (drug delivery OR cancer OR tumor OR uptake OR membrane OR
nanoparticle)}. The engine can also append simulation- and AI-specific queries
for arXiv, but only in the unbounded mode, which was not used here.
Differences between sources in \cref{sec:results} therefore come from the
sources, not from different query sets.
\end{ModelingNote}

\subsection{Metadata retrieval}
\label{sec:retrieval}

Four retrievers (M3A--M3D) query the public APIs of Crossref~\cite{hendricks2020crossref},
arXiv, PubMed through NCBI E-utilities, and OpenAlex~\cite{priem2022openalex},
each returning at most $N_{\max}$ records per query. Crossref contributes
cross-publisher metadata and publisher full-text links; arXiv contributes
preprints with direct PDF links; PubMed contributes biomedical records with
PMID and DOI identifiers but no PDF link; OpenAlex contributes multidisciplinary
metadata, reconstructed abstracts, and every open-access location it knows,
labelled as best, primary or other. Crossref and OpenAlex apply the year window
at the source; arXiv and PubMed do not, so the window is enforced again
centrally (\cref{sec:dedup}).

A shared rate-limit layer (M3) enforces a minimum interval per source (for
example \SI{0.11}{s} for Crossref and at least \SI{5}{s} for arXiv), retries
transient failures (HTTP 408, 425, 429, 500, 502, 503 and 504, and 403 for
OpenAlex) with exponential back-off, uses a longer cool-down for repeated arXiv
429 responses, and defers all remaining OpenAlex queries once its daily quota is
exhausted. Each query is checkpointed
as started, completed with its records, or failed with its error, and failed
queries are exported for a later retry.

\subsection{Year validation, merging and deduplication}
\label{sec:dedup}

Retrieved records first pass a year check: a record is kept only if a four-digit
year can be parsed from it and lies in $[y_0,y_1]$; the supported window starts
in 2000. Records are then merged on a canonical key,
\begin{equation}\label{eq:key}
  \kappa(r)=
  \begin{cases}
    \bigl(\textsf{doi},\ \nu(d_r)\bigr) & \text{if record } r \text{ has a DOI } d_r,\\[2pt]
    \bigl(\textsf{title},\ \nu(t_r)\bigr) & \text{otherwise,}
  \end{cases}
\end{equation}
where $\nu$ lower-cases and trims a string, and for a title also collapses
internal white space. When two records
share a key, the first one is kept and its empty fields (abstract, PMID, PDF
URL, journal, OpenAlex identifier and others) are filled from the second; the
OpenAlex PDF locations of both are pooled. The database applies a second check
on insertion, matching a normalised DOI or a title stripped of punctuation, so
a record already stored by an earlier run is updated, not duplicated, and its
relevance score is replaced by the latest one. This check falls back to the
title even when both records carry different DOIs.

\begin{ModelingNote}[Source attribution is order dependent]
A merged record keeps the source label of the first record seen. Sources are
queried in the fixed order Crossref, arXiv, PubMed, OpenAlex, so a paper
returned by all four is credited to Crossref. The per-source counts in
\cref{sec:sources} therefore measure \emph{first} attribution, not unique
contribution. The merged list of contributing sources is not stored with the
record, but every source's raw response to every query is kept in the
checkpoint store, and \cref{sec:overlap} reconstructs the overlap between
sources from it.
\end{ModelingNote}

\subsection{Domain-weighted relevance scoring}
\label{sec:relevance}

The ranker (M4) scores each unique record from a single lower-cased text
$x(p)$ that concatenates its title, abstract, keywords, journal name, source
label, DOI and URL; in practice keywords are empty and the journal name is
supplied only by OpenAlex. Eight positive concept groups $g$ and one out-of-scope group
are each defined by a list of regular expressions $\Pi_g$ (7 to 22 patterns per
group; \cref{tab:weights}). We write $[S]$ for the Iverson bracket, which
equals 1 when the statement $S$ is true and 0 otherwise. The signal of a group
is the number of \emph{distinct} patterns $\pi\in\Pi_g$ that occur at least once
in $x(p)$,
\begin{equation}\label{eq:signal}
  n_g(p)=\sum_{\pi\in\Pi_g}\bigl[\,\pi \text{ matches } x(p)\,\bigr],
\end{equation}
so a term repeated many times counts once, and a group can contribute through
several different terms.

\begin{table}[tbp]
  \caption{Concept groups of the relevance function, with pattern counts,
  weights $w_g$ and example patterns. The out-of-scope group subtracts a
  penalty (\cref{eq:penalty}).}
  \label{tab:weights}
  \centering\small
  \begin{tabularx}{\linewidth}{@{}l c c S[table-format=1.1] Y@{}}
    \toprule
    \DDHeadRow
    \DDHead{Concept group} & \DDHead{Symbol} & \DDHead{$|\Pi_g|$} & {\DDHead{$w_g$}} & \DDHead{Example patterns} \\
    \midrule
    Mechanical properties          & mech & 14 & 4.5 & stiffness, Young's modulus, deformability, AFM \\
    Nanoparticle types             & NP   & 21 & 4.0 & nanoparticle, liposome, PLGA, dendrimer, exosome \\
    Membrane, uptake and delivery  & mem  & 20 & 4.0 & lipid bilayer, endocytosis, drug delivery, EPR effect \\
    Membrane interaction           & int  & 11 & 3.0 & wrapping energy, adhesion energy, Helfrich \\
    Simulation and free energy     & sim  & 16 & 2.5 & molecular dynamics, coarse-grained, umbrella sampling \\
    Targeting and binding          & tgt  & 11 & 2.0 & ligand--receptor, multivalency, PEGylation, transferrin \\
    AI for nanoparticle design     & ai   &  7 & 2.0 & machine learning nanoparticle, QSAR \\
    Experimental characterisation  & exp  & 12 & 1.5 & dynamic light scattering, TEM, flow cytometry \\
    \midrule
    Out of scope                   & oos  & 22 & {$-$} & electro-optic, battery, solar cell, photocatalysis \\
    \bottomrule
  \end{tabularx}
\end{table}

A record is scored only if it carries a nanoparticle, membrane or interaction
signal; otherwise its score is zero:
\begin{equation}\label{eq:gate}
  G(p)=\bigl[\,n_{\mathrm{NP}}>0 \;\lor\; n_{\mathrm{mem}}>0 \;\lor\; n_{\mathrm{int}}>0\,\bigr].
\end{equation}
For a gated record, the raw score sums capped group signals, adds bonuses for
co-occurring concepts and subtracts an out-of-scope penalty.

\begin{GoverningEquation}{Domain-weighted relevance score}[M4]
\begin{equation}\label{eq:score}
  R_{\mathrm{raw}}(p)=\sum_{g} w_g\,\min\bigl(n_g,4\bigr)\;+\;B(p)\;-\;P(p)
\end{equation}
\begin{equation}\label{eq:bonus}
\begin{split}
  B(p)={}&5\,[\mathrm{NP}\wedge\mathrm{mech}]+5\,[\mathrm{NP}\wedge\mathrm{mem}]
        +4\,[\mathrm{mech}\wedge\mathrm{mem}]
        +6\,[\mathrm{NP}\wedge\mathrm{mech}\wedge\mathrm{mem}]\\
        &+3\,[\mathrm{sim}\wedge(\mathrm{NP}\vee\mathrm{mem})]
        +2\,[\mathrm{tgt}\wedge\mathrm{mem}]
\end{split}
\end{equation}
\begin{equation}\label{eq:penalty}
  P(p)=5\,\min\bigl(n_{\mathrm{oos}},4\bigr)\times
  \begin{cases}\tfrac12 & \text{if } n_{\mathrm{NP}}>0 \text{ and } n_{\mathrm{mem}}>0,\\ 1 & \text{otherwise}\end{cases}
\end{equation}
\begin{equation}\label{eq:norm}
  R(p)=G(p)\cdot\min\!\Bigl\{1,\ \max\!\Bigl(0,\ \frac{R_{\mathrm{raw}}(p)}{40}\Bigr)\Bigr\}
\end{equation}
\end{GoverningEquation}

\noindent
The sum in \cref{eq:score} runs over the eight positive groups of
\cref{tab:weights}, $w_g$ is the weight of group $g$, and each signal is capped
at 4 so that no single group dominates. $B(p)$ is the co-occurrence bonus,
$P(p)$ the out-of-scope penalty, and $n_{\mathrm{oos}}$ the signal of the
out-of-scope group. Inside the Iverson brackets of \cref{eq:bonus} a group
symbol stands for the statement that its signal is non-zero, so
$[\mathrm{NP}\wedge\mathrm{mech}]=1$ when $n_{\mathrm{NP}}>0$ and
$n_{\mathrm{mech}}>0$. The divisor 40 in \cref{eq:norm} sets the raw score at
which $R$ saturates, and the outer $\min$ and $\max$ keep $R$ in $[0,1]$. The
bonuses encode the target of
this study, which is mechanics-informed nanoparticle design for delivery rather
than nanomedicine in general: the strongest bonus rewards the joint presence of
nanoparticle, mechanical and membrane terms. The penalty is halved for records
that carry both a nanoparticle and a membrane or delivery signal, because such
papers may mention an out-of-scope term in passing. Scores are rounded to three decimals, and records
with $R(p)<\theta$ are discarded before download. We use $\theta=0.15$.
\Cref{tab:bands} gives a heuristic reading of the score bands, used only for
reporting.

\begin{table}[tbp]
  \caption{Heuristic interpretation of score bands.}
  \label{tab:bands}
  \centering\small
  \begin{tabular}{@{}l l@{}}
    \toprule
    \DDHeadRow
    \DDHead{Score band} & \DDHead{Reading} \\
    \midrule
    $0.80\le R\le1.00$ & Core paper \\
    $0.60\le R<0.80$   & Strongly relevant \\
    $0.40\le R<0.60$   & Useful background \\
    $0.15\le R<0.40$   & Weak \\
    $R<0.15$           & Excluded \\
    \bottomrule
  \end{tabular}
\end{table}

\begin{ModelingNote}[Saturation and quantisation of $R$]
Two properties of \cref{eq:norm} shape every distribution reported later.
\emph{Saturation:} the largest attainable raw score is
$4\sum_g w_g+25=94+25=119$, but $R$ reaches 1 at $R_{\mathrm{raw}}=40$, so all
records above $40$ tie at $R=1$. A title and a one-sentence abstract that
name two nanoparticle terms, two mechanical terms and four delivery terms
already score $R_{\mathrm{raw}}=33+20=53$ (Appendix~\ref{app:example}).
\emph{Quantisation:} all weights, bonuses and penalties are multiples of $0.5$,
so $R$ lies on a lattice of step $0.5/40=0.0125$; and because the dominant
groups add 4 raw points per matched pattern, typical scores cluster at steps of
$4/40=0.1$; the acquired PDFs of the main run concentrate in the bins starting
at 0.20, 0.30, 0.40 and 0.50 (\cref{fig:relevance}). Histograms of $R$ therefore show a
regular comb that reflects the weights, not structure in the literature.
\end{ModelingNote}

\subsection{Cascading PDF acquisition}
\label{sec:cascade}

\begin{figure}[tbp]
  \centering
\begin{tikzpicture}[
    x=1mm, y=1mm,
    box/.style={text width=30mm, minimum height=9mm, font=\footnotesize, inner sep=2.2pt},
    side/.style={text width=27mm, minimum height=9mm, font=\footnotesize, inner sep=2.2pt},
    dec/.style={dddecision, text width=30mm, minimum height=9mm, font=\footnotesize, inner sep=2.2pt},
    cstep/.style={font=\scriptsize, text=DDInk, anchor=west, inner sep=0.6pt},
    num/.style={circle, fill=DDNavy, text=white, font=\tiny\bfseries, inner sep=0.5pt, minimum size=3.4mm},
  ]
  \node[ddstructure, box] (in) at (0,0) {Retained record $p$\\[-1pt]{\scriptsize from the SQLite corpus}};
  \node[dec] (ex) at (0,-15) {Valid PDF already at its target path?};
  \node[ddresult, side] (reuse) at (-45,-15) {Reuse the file\\[-1pt]{\scriptsize status \texttt{exists}}};
  \draw[ddflow] (in) -- (ex);
  \draw[ddgate] (ex) -- node[ddedgelabel, above]{yes} (reuse);

  \node[ddmethod, text width=78mm, minimum height=36mm, inner sep=2.5pt, anchor=north] (cand) at (0,-24.5) {};
  \node[font=\footnotesize\bfseries, text=DDIndigo, anchor=north west] at ($(cand.north west)+(1.8,-1.2)$) {Build the ordered candidate list $\mathcal{C}(p)$};
  \foreach \i/\txt [count=\k] in {
      1/{Direct \texttt{pdf\_url} supplied by the retriever},
      2/{OpenAlex locations: best OA, primary, all others},
      3/{Crossref full-text links whose content type is PDF},
      4/{arXiv rewrite of \texttt{/abs/}\textit{id} as \texttt{/pdf/}\textit{id}\texttt{.pdf}},
      5/{Unpaywall: best OA location, then all others (DOI only)}} {
    \node[num] (n\i) at ($(cand.north west)+(5,-7.6-5.0*\k+5.0)$) {\i};
    \node[cstep, right=1.4mm of n\i] {\txt};
  }
  \node[font=\scriptsize\itshape, text=DDMeta, anchor=south] at ($(cand.south)+(0,0.8)$) {exact duplicate URLs removed, first occurrence kept};
  \draw[ddflow] (ex) -- node[ddedgelabel, right]{no} (cand.north);

  \node[dec] (any) at (0,-71) {$|\mathcal{C}(p)|>0$?};
  \node[ddcontrol, side] (nourl) at (-45,-71) {No candidate\\[-1pt]{\scriptsize status \texttt{no\_pdf\_url}}};
  \draw[ddflow] (cand.south) -- (any);
  \draw[ddreject] (any) -- node[ddedgelabel, above]{no} (nourl);

  \node[ddstructure, box] (get) at (0,-86) {Request candidate $j$\\[-1pt]{\scriptsize GET, 30\,s timeout, browser headers}};
  \draw[ddflow] (any) -- node[ddedgelabel, right]{yes, $j=1$} (get);

  \node[dec] (f403) at (0,-101) {HTTP 403 on the first try?};
  \node[ddmethod, side] (retry) at (-45,-101) {Visit the site origin, wait 2\,s, retry once};
  \draw[ddflow] (get) -- (f403);
  \draw[ddgate] (f403) -- node[ddedgelabel, above]{yes} (retry);
  \draw[ddreturn] (retry.north) |- (get.west);

  \node[dec] (ok) at (0,-116) {HTTP 200 and \texttt{\%PDF} in the first 1\,KiB?};
  \node[ddresult, side] (save) at (45,-116) {Save the PDF; credit the resolver of $j$\\[-1pt]{\scriptsize status \texttt{downloaded}}};
  \draw[ddflow] (f403) -- node[ddedgelabel, right]{no} (ok);
  \draw[ddgate] (ok) -- node[ddedgelabel, above]{yes} (save);

  \node[dec] (more) at (0,-131) {$j<|\mathcal{C}(p)|$?};
  \node[ddcontrol, side] (fail) at (-45,-131) {All candidates failed\\[-1pt]{\scriptsize each failure logged}};
  \draw[ddflow] (ok) -- node[ddedgelabel, right]{no} (more);
  \draw[ddreject] (more) -- node[ddedgelabel, above]{no} (fail);
  \draw[ddreturn] (more.east) -- (65,-131) node[ddedgelabel, below, pos=0.5]{yes, next $j$}
        -- (65,-86) -- (get.east);

  \node[ddevidence, text width=96mm, font=\scriptsize, minimum height=6mm, inner sep=2pt] (log) at (0,-144)
     {Every attempt is written to \texttt{download\_attempts}: resolver, URL, domain, HTTP status, time, outcome};
  \draw[DDGreen!60, densely dotted, line width=0.5pt] (more.south) -- (log.north);
\end{tikzpicture}
  \caption{The cascading PDF resolver (M5), drawn from the code path. A file
  counts as a PDF only if the response is HTTP 200 and the bytes \Code{\%PDF}
  occur in its first kilobyte. A first HTTP 403 triggers one retry after the
  site origin is visited. The resolver of the first successful candidate is
  credited with the download.}
  \label{fig:cascade}
\end{figure}
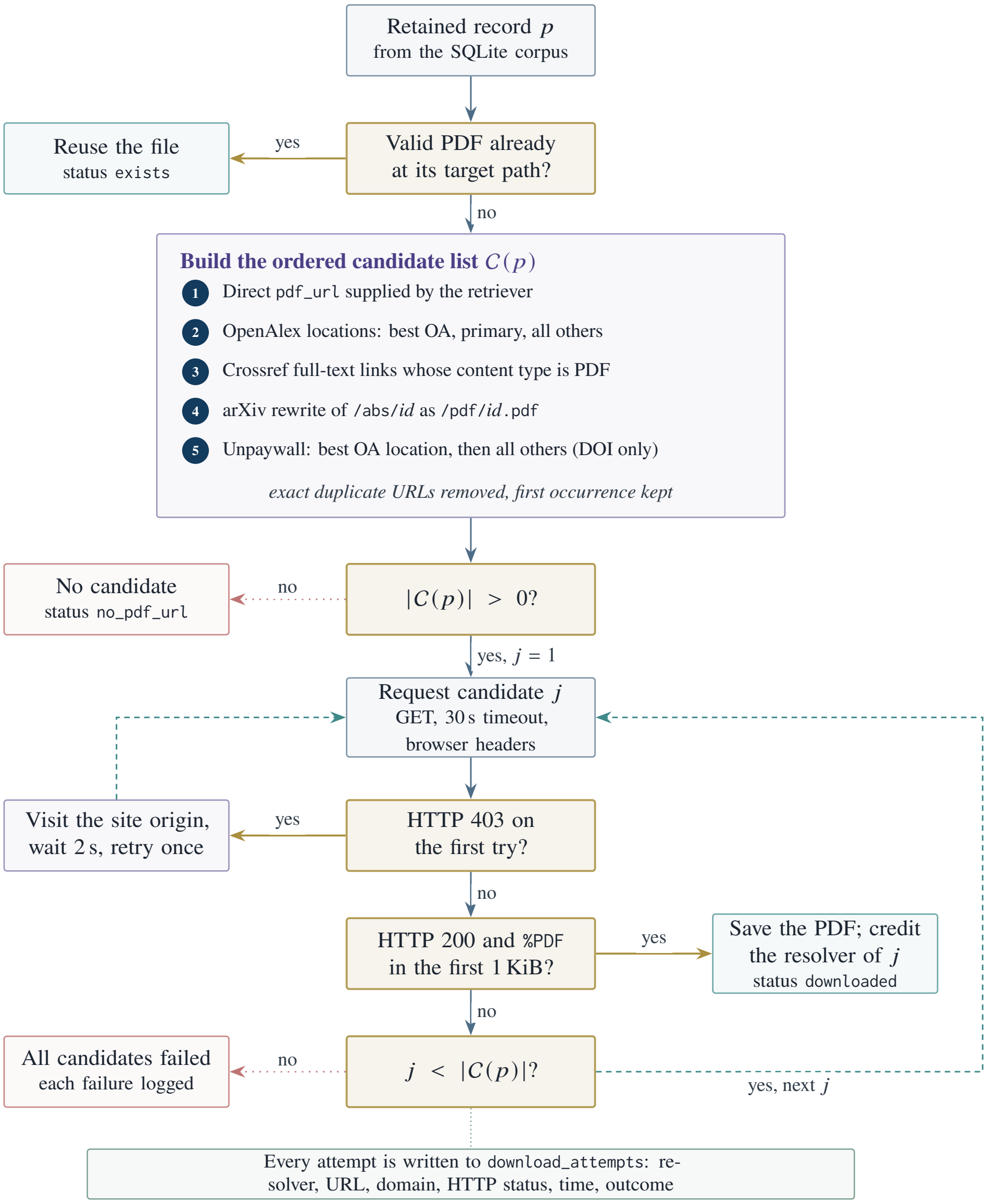

Metadata rarely guarantee full text: links may be missing, point to a landing
page, or be refused. The downloader (M5) therefore builds, for each retained
record $p$, an ordered list of candidate URLs $\mathcal{C}(p)$ and tries them in
turn until one returns a valid PDF (\cref{fig:cascade}). The list is built in
five steps:
(1) the direct PDF link supplied by the retriever;
(2) every OpenAlex location that lists a PDF URL, best open-access location
first;
(3) Crossref full-text links whose declared content type is PDF;
(4) for any record whose URL points to an arXiv abstract page, that URL
rewritten to the PDF endpoint
(\Code{arxiv.org/abs/<id>} becomes \Code{arxiv.org/pdf/<id>.pdf}); and
(5) when a DOI exists, the best and then every other open-access location
returned by Unpaywall~\cite{piwowar2018state}. Exact duplicate URLs are
removed, keeping the first occurrence.

Requests use browser-like headers with a contact address, a \SI{30}{s} timeout
and redirects. A first HTTP 403 triggers a visit to the site origin, a
\SI{2}{s} wait and one retry. A response is accepted only if its status is 200
and the PDF signature \Code{\%PDF} occurs in its first \SI{1024}{bytes}; HTML
pages and other content are rejected and logged with their domain and status.
Files are named from the sanitised title, truncated to 80 characters (or from
the DOI when the title is empty), and a valid file already at that path is
reused. Each attempt is written to the database with its resolver label,
candidate rank, URL, domain, HTTP status, elapsed time and outcome. The module
uses only openly accessible locations and does not bypass publisher access
controls.

For reporting, the resolver labels are collapsed into four provenance groups:
Crossref, arXiv, OpenAlex and Unpaywall. Step (1) has no group of its own,
because a direct link carries the OpenAlex location label when a merged OpenAlex
record supplied one and the label of the first-attributed source otherwise.
Since merging fills a missing PDF link and its label independently, a direct
link can be credited to a group other than the host it points to (an arXiv URL
labelled as an OpenAlex location, for example); the group shares reported in
\cref{sec:resolvers} are therefore approximate. The acquisition of a set of
$N_{\mathrm{ret}}$ retained records, of which $N_{\mathrm{url}}$ have at least
one candidate and $N_{\mathrm{pdf}}$ yield a validated PDF, factorises as
\begin{KeyEquation}{Acquisition yield}[coverage times success]
\begin{equation}\label{eq:yield}
  \eta=\frac{N_{\mathrm{pdf}}}{N_{\mathrm{ret}}}
      =\underbrace{\frac{N_{\mathrm{url}}}{N_{\mathrm{ret}}}}_{\phi\ \text{(URL coverage)}}
       \times
       \underbrace{\frac{N_{\mathrm{pdf}}}{N_{\mathrm{url}}}}_{\psi\ \text{(download success)}} .
\end{equation}
\end{KeyEquation}
\noindent
$\phi$ is a property of the metadata: whether any index knows an open location.
$\psi$ is a property of the web: whether that location actually serves a PDF to
a script.

\subsection{Enrichment}
\label{sec:enrichment}

\paragraph{Citations (M7)} Each retained record receives a BibTeX entry. When
a DOI exists, the entry is obtained by DOI content negotiation; otherwise, or if
negotiation fails, a local entry is built from the stored title, authors, year
and URL, typed \Code{@article} for records from Crossref, PubMed or OpenAlex and
\Code{@misc} otherwise. Entries carry unique citation keys and are exported as
one \Code{.bib} file.

\paragraph{Thematic labels (M8)} The keyword classifier counts occurrences of
the terms of eleven predefined themes (for example \textit{drug delivery and
cancer}, \textit{cellular uptake}, \textit{mechanics and elasticity}) in the
title and abstract, and assigns the theme with the largest count; a record with
no matching term is labelled \textit{unclassified}. An optional semantic mode
clusters the stored embeddings with $k$-means and names each cluster by its
dominant keyword theme. The labels support browsing of the corpus; they are not
evaluated in this paper.

\paragraph{Embeddings (M6, optional)} Title and abstract can be encoded with
\Code{text-embedding-3-large} into $\mathbf{e}_p\in\Reals^{3072}$ and stored
per paper. A natural-language query $\mathbf{q}$ is embedded with the same
model, and records are ranked by cosine similarity
$\mathrm{sim}(\mathbf{q},\mathbf{e}_p)=\mathbf{q}\cdot\mathbf{e}_p/(\lVert\mathbf{q}\rVert\,\lVert\mathbf{e}_p\rVert)$.
The same similarity supports related-paper search, and the optional thematic
clustering of M8 runs $k$-means on the embeddings. Embeddings are not used by
the ranking of \cref{eq:norm}.

\subsection{Adapting the pipeline to another domain}
\label{sec:adaptation}

Orchestration, retrieval, rate control, storage, deduplication, PDF acquisition,
citation export and analytics are domain independent. A new domain replaces the
\Term{vocabulary pack}, which is at present a set of constants edited in the
module source: the anchor families, context vocabularies and templates
of M2; the concept groups, weights, bonuses and out-of-scope list of M4; and the
themes of M8. The out-of-scope list matters: the nanoparticle configuration
penalises \textit{electro-optic} and \textit{lithium niobate}, so a move to
electro-optic materials must replace M4 and not only the query anchors.

\section{Experimental design}
\label{sec:design}

\subsection{Runs}
\label{sec:runs}

We report three runs (\cref{tab:configurations}). The main run, Q500--NM,
targets nanoparticle--membrane interaction in cancer drug delivery with
$m=50$ queries from each of the ten families, that is 500 queries per source
and \num{2000} source-specific queries, each returning at most 25 records. Two
smaller runs, Q60--NM and Q60--EO, use 60 queries per source ($m=6$) and differ
only in the vocabulary pack. Q60--EO is a cross-check on a domain unrelated to
drug delivery: Q60--EO replaces the query vocabularies and
templates (M2), the concept groups and out-of-scope list of the ranker (M4) and
the themes (M8) with an electro-optic materials configuration, and leaves the
pipeline logic unchanged. In Q60--EO, 55 of the 60 PubMed queries completed.
All runs use the publication window 2000--2026 and the threshold $\theta=0.15$.

\begin{table}[tbp]
  \caption{Run configurations and raw retrieval. NM: nanoparticle--membrane;
  EO: electro-optic materials. Per-source entries are in the order Crossref /
  arXiv / PubMed / OpenAlex. PubMed returns fewer records than the other
  sources because its queries carry the Boolean clause of \cref{sec:queries}.}
  \label{tab:configurations}
  \centering\small
  \begin{tabular}{@{}l c c c@{}}
    \toprule
    \DDHeadRow
    \DDHead{Setting} & \DDHead{Q500--NM} & \DDHead{Q60--NM} & \DDHead{Q60--EO} \\
    \midrule
    Domain                          & NP--membrane      & NP--membrane  & Electro-optic \\
    Queries per family, $m$         & 50                & 6             & 6 \\
    Completed queries per source    & 500/500/500/500   & 60/60/60/60   & 60/60/55/60 \\
    Records per query, $N_{\max}$   & 25                & 25            & 25 \\
    Raw records per source          & \num{12500}/\num{12500}/\num{5591}/\num{12327} & 1500/1500/771/1488 & 1500/1500/441/1483 \\
    Raw records, total              & \num{42918}       & 5259          & 4924 \\
    Retained records, $R\ge\theta$  & 5863              & 1360          & 1349 \\
    Publication window              & 2000--2026        & 2000--2026    & 2000--2026 \\
    Relevance threshold, $\theta$   & 0.15              & 0.15          & 0.15 \\
    \bottomrule
  \end{tabular}
\end{table}

\subsection{Metrics}
\label{sec:metrics}

\paragraph{Stage retention} For each stage we report the number of records that
leave it and the fraction of its input that this represents.

\paragraph{Source overlap} The merged record keeps only its first source
(\cref{sec:dedup}), so overlap is reconstructed from the checkpoint store,
which holds every source's raw response to every query. A retained record is
counted as returned by a source when that source returned a year-valid record
with the same normalised DOI or the same normalised title. For each source we
report the retained records it returned, the number returned by no other
source, and the share of the final set covered by the best combination of
$n=1,2,3$ sources.

\paragraph{Acquisition} URL coverage $\phi$, download success $\psi$ and yield
$\eta$ follow \cref{eq:yield}, overall, per first-attributed source and per
relevance band (\cref{tab:bands}). For a resolver group $j$ with $A_j$ download
attempts and $S_j$ successes we report the conditional success rate and the
share of acquired PDFs,
\begin{equation}\label{eq:resolver}
  s_j=\frac{S_j}{A_j},\qquad \sigma_j=\frac{S_j}{\sum_{j'}S_{j'}} .
\end{equation}
Because the cascade stops at the first success, a resolver late in the order
sees only the records that the earlier ones failed to resolve. $s_j$ is
therefore conditional on the cascade order and is not a head-to-head comparison
of resolvers.

\paragraph{Precision of the highest-scored records} The 100 highest-scored
retained records of Q500--NM were labelled by hand. A record was labelled
relevant ($y_i=1$) when it studies nanoparticles or nanocarriers in relation to
membrane interaction, cellular uptake, cancer drug delivery, targeting,
ligand--receptor binding, biodistribution, or the effect of mechanics or design
on these; a record about nanoparticles without a meaningful link to membrane
interaction or drug delivery was labelled irrelevant ($y_i=0$). With $n=100$
labelled records, the precision $\hat p=\frac{1}{n}\sum_{i=1}^{n}y_i$ is
reported with the \SI{95}{\percent} Wilson score
interval~\cite{wilson1927probable,manning2008introduction},
\begin{equation}\label{eq:wilson}
  \frac{\hat p+\dfrac{z^2}{2n}\pm z\sqrt{\dfrac{\hat p(1-\hat p)}{n}+\dfrac{z^2}{4n^2}}}{1+\dfrac{z^2}{n}},
  \qquad z=1.96 ,
\end{equation}
where $z$ is the 0.975 quantile of the standard normal distribution. This
interval, unlike the normal approximation, stays inside $[0,1]$ when $\hat p$ is
close to 1.

\section{Results}
\label{sec:results}

\subsection{From raw records to a PDF corpus}
\label{sec:funnel}

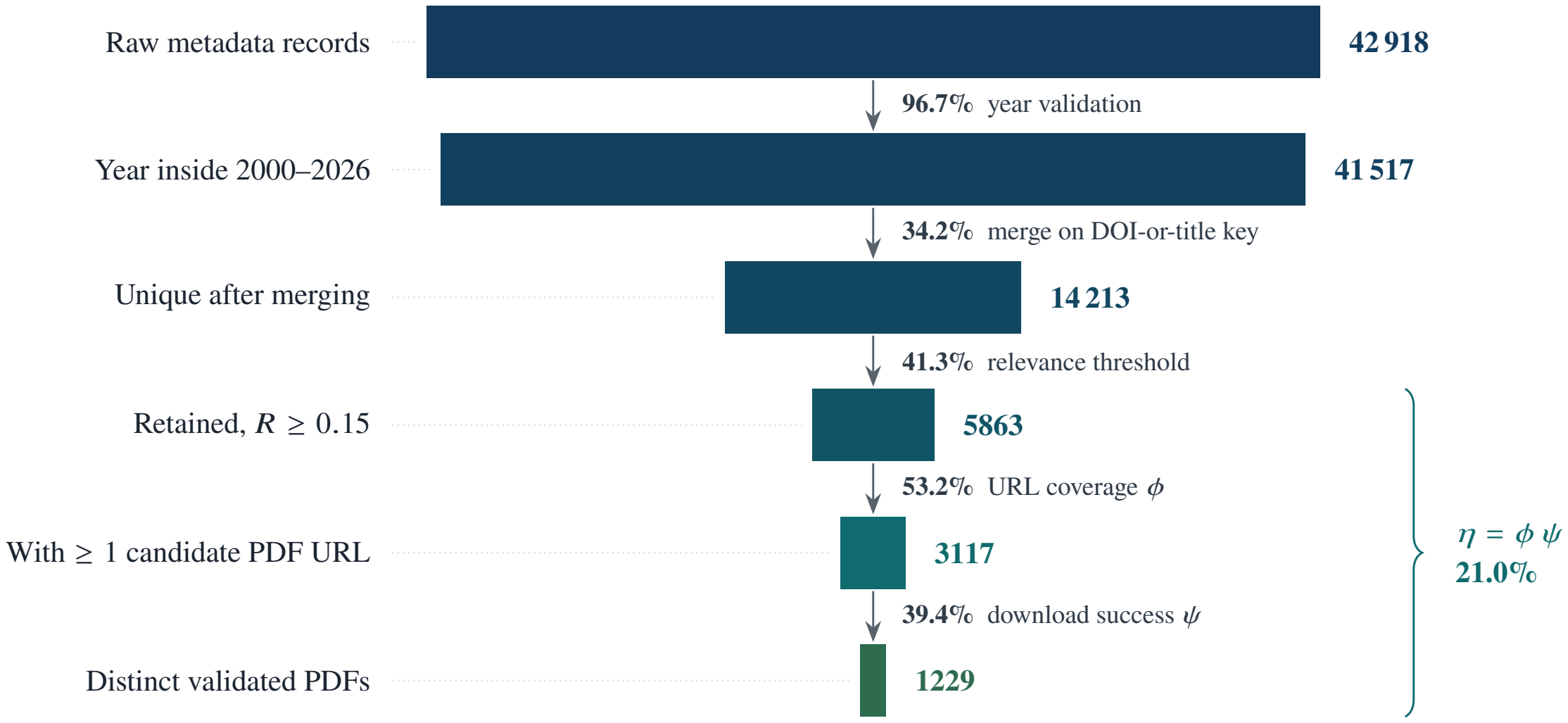
\begin{figure}[tbp]
  \centering
\begin{tikzpicture}[x=1mm, y=1mm,
    lab/.style={font=\footnotesize, text=DDInk, anchor=east, align=right},
    cnt/.style={font=\footnotesize\bfseries, anchor=west},
    ret/.style={font=\scriptsize, text=DDMeta, anchor=west, align=left},
  ]
  \foreach \c/\w/\txt/\col [count=\i] in {
      42918/84.00/{Raw metadata records}/DDNavy,
      41517/81.26/{Year inside 2000--2026}/DDNavy!90!DDTeal,
      14213/27.82/{Unique after merging}/DDNavy!75!DDTeal,
      5863/11.48/{Retained, $R\ge0.15$}/DDNavy!45!DDTeal,
      3117/6.10/{With $\ge1$ candidate PDF URL}/DDTeal,
      1229/2.41/{Distinct validated PDFs}/DDGreen} {
    \pgfmathsetmacro{\y}{-12*(\i-1)}
    \fill[\col] (62-\w/2,\y-3.4) rectangle (62+\w/2,\y+3.4);
    \node[lab] at (16,\y) {\txt};
    \pgfmathsetmacro{\xr}{62+\w/2+1.5}
    \node[cnt, text=\col] at (\xr,\y) {\num{\c}};
    \draw[DDRule, line width=0.4pt, densely dotted] (16.8,\y) -- (62-\w/2-1,\y);
  }
  \foreach \i/\r/\op in {1/96.7/{year validation},
                         2/34.2/{merge on DOI-or-title key},
                         3/41.3/{relevance threshold},
                         4/53.2/{URL coverage $\phi$},
                         5/39.4/{download success $\psi$}} {
    \pgfmathsetmacro{\ya}{-12*(\i-1)-3.6}
    \pgfmathsetmacro{\yb}{-12*\i+3.6}
    \draw[ddflow, draw=DDMeta!80] (62,\ya) -- (62,\yb);
    \node[ret] at (63.5,{(\ya+\yb)/2}) {\textbf{\r\%}\enspace\op};
  }
  \draw[decorate, decoration={brace, amplitude=1.6mm}, DDTeal, line width=0.55pt]
        (112,-32.6) -- (112,-63.4);
  \node[font=\footnotesize, text=DDTeal, anchor=west, align=left] at (115.5,-48)
       {$\eta=\phi\,\psi$\\[1pt]\textbf{21.0\%}};
\end{tikzpicture}
  \caption{Record counts through the Q500--NM run, with the fraction of each
  stage's input that survives it. Bar width is proportional to the count. The
  last two transitions are the URL coverage $\phi$ and the download success
  $\psi$ of \cref{eq:yield}; their product is the acquisition yield
  $\eta=\SI{21.0}{\percent}$ of retained records (\SI{2.9}{\percent} of raw
  records).}
  \label{fig:funnel}
\end{figure}

The \num{2000} queries of Q500--NM could return at most \num{50000} records;
they returned \num{42918} (\SI{85.8}{\percent} of the ceiling). Year validation
removed \num{1149} records without a parseable year and 252 records outside
2000--2026, leaving \num{41517}. Merging on the key of \cref{eq:key} reduced
these to \num{14213} unique records. Almost all of this reduction is repetition
within a source: 500 related queries sent to the same source return the same
papers many times, whereas only 315 of the \num{14213} unique records
(\SI{2.2}{\percent}) were returned by more than one source. The relevance
threshold retained \num{5863} records (\SI{41.3}{\percent} of the unique
records), \num{3117} of which had at least one candidate PDF URL, and
\num{1229} distinct validated PDFs were acquired (\cref{fig:funnel}).

\begin{KeyFinding}[Where the relevant records are lost]
The threshold removes more records in number (\num{8350}), but acquisition
loses the largest fraction, and it loses records already judged relevant. Of
the \num{5863} retained records, \num{4634} (\SI{79.0}{\percent}) produced no
PDF: \num{2746} had no candidate URL in any index, and \num{1888} had candidates
that all failed. Open-access availability, not the search, decided how much of
the relevant set became full text.
\end{KeyFinding}

\subsection{Complementarity of the four sources}
\label{sec:overlap}

The four sources return largely disjoint sets of relevant records
(\cref{fig:overlap}). Of the \num{5863} retained records, \num{5581}
(\SI{95.2}{\percent}) were returned by one source only, 265 by two and 17 by
three; none was returned by all four. Every source contributed records that no
other source returned: PubMed \num{2215} of the \num{2387} retained records it
returned, OpenAlex \num{1777} of \num{2017}, Crossref \num{1223} of \num{1371}
and arXiv 366 of 387. The best single source, PubMed, covers
\SI{40.7}{\percent} of the retained set; the best pair (PubMed and OpenAlex)
covers \SI{72.8}{\percent} and the best three (Crossref, PubMed and OpenAlex)
\SI{93.8}{\percent}. For the acquired PDFs the best single source is OpenAlex
(\SI{40.0}{\percent}), and arXiv belongs to the best pair
(\SI{70.2}{\percent}) and the best three (\SI{85.6}{\percent}), because almost
every arXiv record becomes full text.

\begin{DDWideFigure}[tbp]
  \centering
\pgfplotstableread{Data/q500_overlap.dat}\ovdata
\pgfplotstableread{Data/q500_bestk.dat}\bkdata
\begin{tikzpicture}
  \begin{groupplot}[group style={group size=2 by 1, horizontal sep=19mm},
                    ddlabj, width=0.34\linewidth, height=0.24\linewidth]
  \nextgroupplot[
      xbar stacked, bar width=7pt,
      xmin=0, xmax=3500,
      xtick={0,1000,2000,3000},
      ytick=data, yticklabels from table={\ovdata}{source},
      y dir=reverse, enlarge y limits=0.18,
      yticklabel style={font=\scriptsize, color=DDInk},
      xlabel={Retained records returned by the source},
      scaled x ticks=false,
      xticklabel style={/pgf/number format/.cd, 1000 sep={}},
      grid=none, xmajorgrids,
      legend style={at={(0.98,0.96)}, anchor=north east, font=\tiny},
      title={\textbf{a}\enspace Exclusive and shared records},
      title style={font=\scriptsize\bfseries}]
    \addplot[draw=DDNavy, fill=DDNavy!75] table[x=exclusive, y=idx]{\ovdata};
    \addplot[draw=DDOrange, fill=DDOrange!70] table[x=shared, y=idx]{\ovdata};
    \legend{Only this source, Also another source}
  \nextgroupplot[
      xmin=0.7, xmax=4.3, ymin=0, ymax=105,
      xtick={1,2,3,4},
      xlabel={Number of sources (best combination)},
      ylabel={Share of final set (\%)},
      grid=major,
      legend style={at={(0.98,0.04)}, anchor=south east, font=\tiny},
      title={\textbf{b}\enspace Coverage of the best $n$ sources},
      title style={font=\scriptsize\bfseries}]
    \addplot[DDNavy, thick, mark=*, mark size=1.8pt] table[x=k, y=retainedpct]{\bkdata};
    \addlegendentry{Retained records}
    \addplot[DDGreen, thick, mark=square*, mark size=1.6pt] table[x=k, y=pdfspct]{\bkdata};
    \addlegendentry{Acquired PDFs}
    \node[font=\tiny, text=DDNavy, anchor=south west] at (axis cs:1.12,45) {PubMed};
    \node[font=\tiny, text=DDGreen, anchor=north west] at (axis cs:1.05,38.5) {OpenAlex};
  \end{groupplot}
\end{tikzpicture}
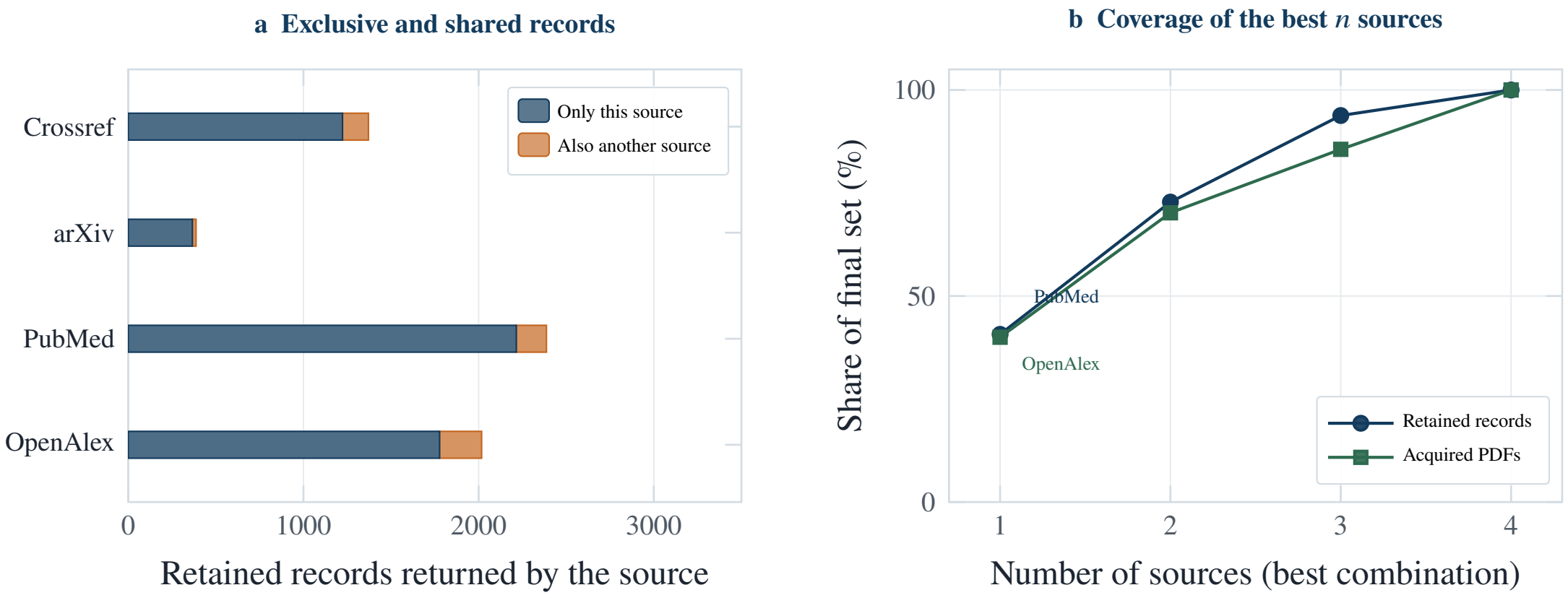
  \caption{Complementarity of the sources in Q500--NM. (a) Retained records
  returned by each source, split into records that no other source returned
  and records that at least one other source also returned. A record counts as
  returned by a source when that source returned a year-valid record with the
  same normalised DOI or title. (b) Share of the \num{5863} retained records and
  of the \num{1229} acquired PDFs covered by the best combination of $n$
  sources; the labels name the best single source.}
  \label{fig:overlap}
\end{DDWideFigure}

\begin{ModelingNote}[What the overlap measures]
The overlap is measured at a depth of 25 records per query. Each source ranks
its own matches, so the same query draws different top-25 lists from different
sources, and deeper retrieval would raise the overlap. A preprint and its
journal version also carry different identifiers and often different titles,
and are then counted as distinct records. The result therefore shows that, at
this depth, no single source returns more than \SI{41}{\percent} of the
retained set; it does not estimate the overlap of the underlying indices.
\end{ModelingNote}

\subsection{Coverage and success by source}
\label{sec:sources}

\Cref{tab:sources} and \cref{fig:sources}a break the retained records down by
first-attributed source. PubMed supplied the most retained records
(\num{2335}, \SI{39.8}{\percent}), followed by OpenAlex (\num{1777}), Crossref
(\num{1369}) and arXiv (382, \SI{6.5}{\percent}). At acquisition the order
changes: arXiv rises from last to second and PubMed falls from first to third.
Almost every arXiv record carries a PDF link ($\phi=0.997$) and almost every
link works ($\psi=0.997$), so arXiv delivers \SI{30.9}{\percent} of the PDFs
from \SI{6.5}{\percent} of the records. PubMed records carry no PDF link of
their own, and only \SI{30.3}{\percent} gain one from merged OpenAlex locations
or from Unpaywall.

\begin{table}[tbp]
  \caption{Retained records, URL coverage, download success and yield by first
  source in Q500--NM (\cref{eq:yield}). A record returned by several sources
  is credited to the first in the order Crossref, arXiv, PubMed, OpenAlex.}
  \label{tab:sources}
  \centering\small
  \begin{tabular}{@{}l S[table-format=4.0] S[table-format=4.0] S[table-format=4.0] S[table-format=1.3] S[table-format=1.3] S[table-format=1.3]@{}}
    \toprule
    \DDHeadRow
    \DDHead{Source} & {\DDHead{Retained}} & {\DDHead{With URL}} & {\DDHead{PDFs}} &
      {\DDHead{$\phi$}} & {\DDHead{$\psi$}} & {\DDHead{$\eta$}} \\
    \midrule
    Crossref & 1369 &  627 & 195 & 0.458 & 0.311 & 0.142 \\
    arXiv    &  382 &  381 & 380 & 0.997 & 0.997 & 0.995 \\
    OpenAlex & 1777 & 1401 & 443 & 0.788 & 0.316 & 0.249 \\
    PubMed   & 2335 &  708 & 211 & 0.303 & 0.298 & 0.090 \\
    \midrule
    All      & 5863 & 3117 & 1229 & 0.532 & 0.394 & 0.210 \\
    \bottomrule
  \end{tabular}
\end{table}

\begin{DDWideFigure}[tbp]
  \centering
\pgfplotstableread{Data/q500_by_source.dat}\srcdata
\begin{tikzpicture}
  \begin{groupplot}[group style={group size=2 by 1, horizontal sep=17mm},
                    ddlabj, width=0.36\linewidth, height=0.29\linewidth]
  \nextgroupplot[
      ybar=0.6pt, bar width=6.2pt,
      ymin=0, ymax=3100,
      xtick=data, xticklabels from table={\srcdata}{source},
      enlarge x limits=0.18,
      ylabel={Records},
      scaled y ticks=false,
      yticklabel style={/pgf/number format/.cd, 1000 sep={}},
      legend style={at={(0.02,0.98)}, anchor=north west, font=\tiny, legend columns=3},
      grid=none, ymajorgrids,
      title={\textbf{a}\enspace Stage counts by first source},
      title style={font=\scriptsize\bfseries, align=left}]
    \addplot[draw=DDNavy, fill=DDNavy!75]  table[x=idx, y=retained]{\srcdata};
    \addplot[draw=DDTeal, fill=DDTeal!60]  table[x=idx, y=withurl]{\srcdata};
    \addplot[draw=DDGreen, fill=DDGreen!80!black] table[x=idx, y=pdfs]{\srcdata};
    \legend{Retained, With URL, PDF}
  \nextgroupplot[
      xmin=0, xmax=1.05, ymin=0, ymax=1.05,
      xlabel={URL coverage $\phi$}, ylabel={Download success $\psi$},
      xtick={0,0.2,...,1}, ytick={0,0.2,...,1},
      title={\textbf{b}\enspace Yield $\eta=\phi\psi$},
      title style={font=\scriptsize\bfseries},
      legend style={at={(0.02,0.98)}, anchor=north west, font=\tiny},
      clip=true]
    \foreach \e in {0.1,0.2,0.4,0.8} {
      \addplot[DDMeta!55, densely dashed, line width=0.45pt, domain=\e:1.05, samples=60, forget plot] {\e/x};
    }
    \node[font=\tiny, text=DDMeta, anchor=west] at (axis cs:0.96,0.105) {0.1};
    \node[font=\tiny, text=DDMeta, anchor=west] at (axis cs:0.96,0.21) {0.2};
    \node[font=\tiny, text=DDMeta, anchor=west] at (axis cs:0.96,0.42) {0.4};
    \node[font=\tiny, text=DDMeta, anchor=south west] at (axis cs:0.93,0.86) {0.8};
    \addplot[only marks, mark=*, mark size=2.1pt, DDNavy] table[x=phi, y=psi]{\srcdata};
    \addlegendentry{Q500, by source}
    \node[font=\tiny, text=DDNavy, anchor=east] at (axis cs:0.975,0.997) {arXiv};
    \node[font=\tiny, text=DDNavy, anchor=north]      at (axis cs:0.458,0.285) {Crossref};
    \node[font=\tiny, text=DDNavy, anchor=north]      at (axis cs:0.788,0.290) {OpenAlex};
    \node[font=\tiny, text=DDNavy, anchor=north]      at (axis cs:0.303,0.272) {PubMed};
    \addplot[only marks, mark=diamond*, mark size=2.8pt, DDTeal] coordinates {(0.532,0.394)};
    \addlegendentry{Q500, all}
    \addplot[only marks, mark=square*, mark size=1.9pt, DDOrange] coordinates {(0.521,0.437)};
    \addlegendentry{Q60, NP--membrane}
    \addplot[only marks, mark=triangle*, mark size=2.6pt, DDIndigo] coordinates {(0.573,0.651)};
    \addlegendentry{Q60, electro-optic}
  \end{groupplot}
\end{tikzpicture}
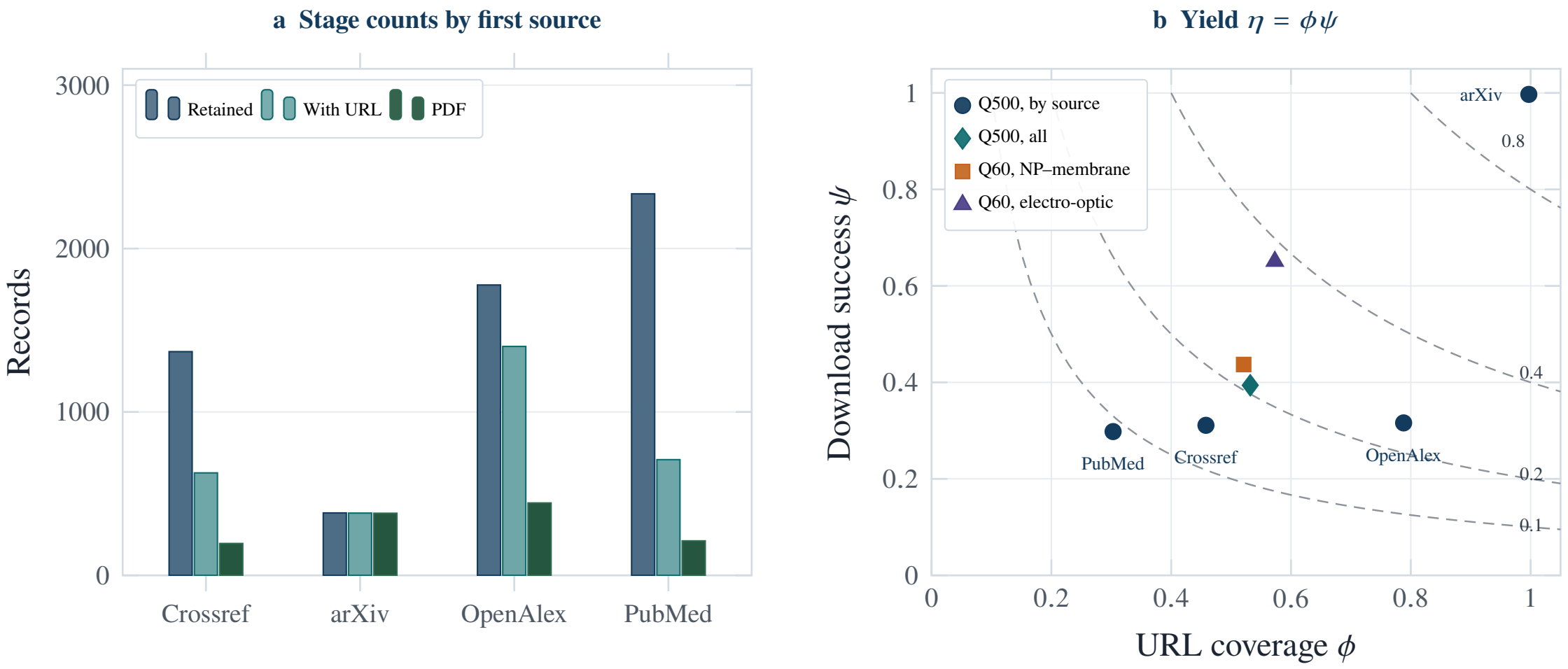
  \caption{Acquisition by source. (a) Retained records, records with at least
  one candidate URL, and acquired PDFs, by first-attributed source (Q500--NM).
  (b) The same sources in the plane of URL coverage $\phi$ and download success
  $\psi$; dashed curves are lines of constant yield $\eta=\phi\psi$. In
  Q500--NM the three non-preprint sources share $\psi\approx0.30$ and differ
  mainly in $\phi$. The run totals of Q500--NM and both Q60 runs are shown for
  comparison.}
  \label{fig:sources}
\end{DDWideFigure}

\begin{KeyFinding}[Why coverage, not retrieval, sets the yield]
For Crossref, OpenAlex and PubMed records in Q500--NM the download success lies
within two percentage points ($\psi=0.298$ to $0.316$), while their coverage
varies from $0.30$ to $0.79$ (\cref{fig:sources}b). Of the \num{3270}
download attempts outside the arXiv group, \num{2410} (\SI{73.7}{\percent})
failed: \SI{70.0}{\percent} of these failures were HTTP 403 refusals,
\SI{19.8}{\percent} HTML pages served with status 200 in place of a PDF,
\SI{5.9}{\percent} HTTP 404 responses, and \SI{4.3}{\percent} other errors. The
losses therefore sit with the hosts behind the URLs rather than with the
metadata. Among these sources, yield tracks coverage: OpenAlex leads because
more of its records carry at least one location ($\phi=0.79$), and PubMed
trails because its records arrive without any. In the smaller Q60--NM run the
same three sources span a wider range ($\psi=0.30$ to $0.40$), so the equality
is approximate. arXiv sits apart because it serves a stable, script-friendly
PDF endpoint for every record it indexes.
\end{KeyFinding}

\subsection{Resolver behaviour}
\label{sec:resolvers}

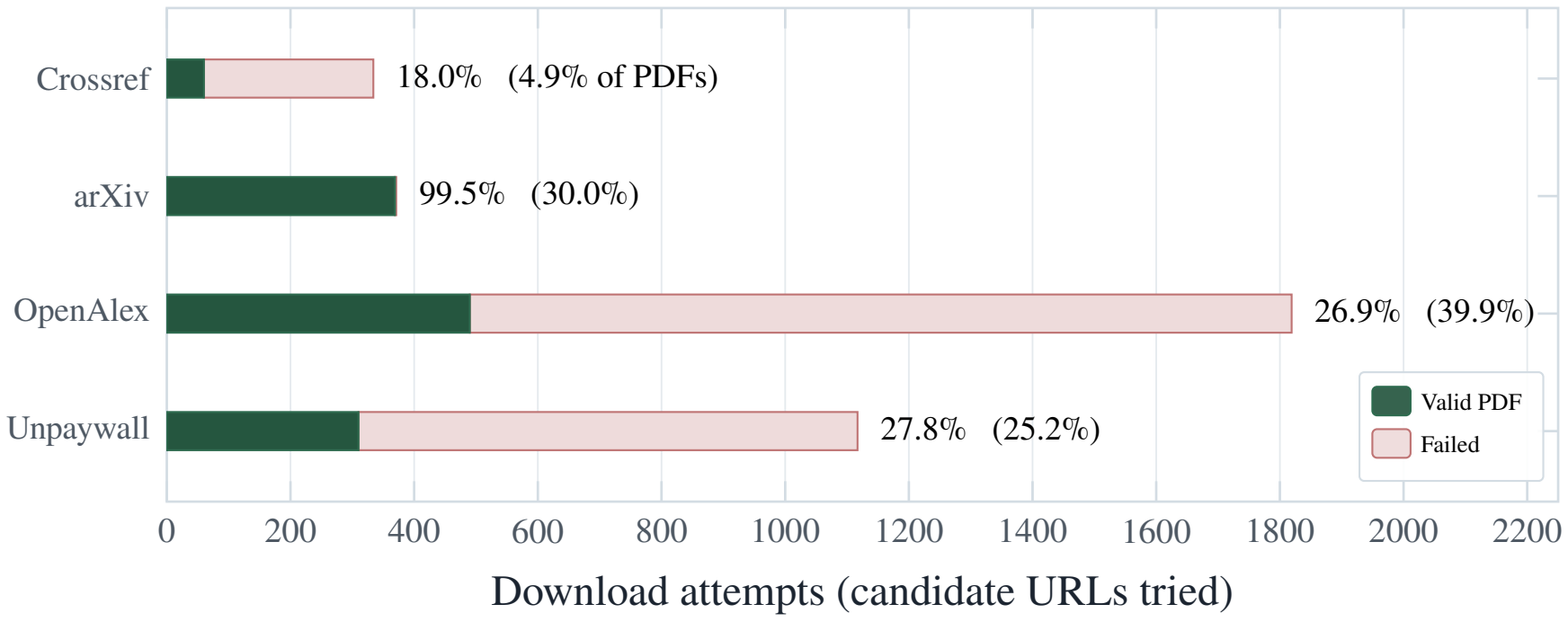
\begin{figure}[tbp]
  \centering
\pgfplotstableread{Data/q500_resolver.dat}\resdata
\begin{tikzpicture}
  \begin{axis}[ddlabj, width=0.62\linewidth, height=0.22\linewidth,
      xbar stacked, bar width=8pt,
      xmin=0, xmax=2250,
      ytick=data, yticklabels from table={\resdata}{resolver},
      y dir=reverse, enlarge y limits=0.2,
      xlabel={Download attempts (candidate URLs tried)},
      scaled x ticks=false,
      xticklabel style={/pgf/number format/.cd, 1000 sep={}},
      grid=none, xmajorgrids,
      legend style={at={(0.99,0.04)}, anchor=south east, font=\tiny},
      legend cell align=left]
    \addplot[draw=DDGreen, fill=DDGreen!80!black] table[x=successes, y=idx]{\resdata};
    \addplot[draw=DDRed!70, fill=DDRed!18] table[x=failures, y=idx]{\resdata};
    \legend{Valid PDF, Failed}
    \node[font=\scriptsize, anchor=west] at (axis cs:344,1) {18.0\% \enspace (4.9\% of PDFs)};
    \node[font=\scriptsize, anchor=west] at (axis cs:381,2) {99.5\% \enspace (30.0\%)};
    \node[font=\scriptsize, anchor=west] at (axis cs:1829,3) {26.9\% \enspace (39.9\%)};
    \node[font=\scriptsize, anchor=west] at (axis cs:1127,4) {27.8\% \enspace (25.2\%)};
  \end{axis}
\end{tikzpicture}
  \caption{Download attempts by resolver group, split into validated PDFs and
  failures (Q500--NM). Labels give the conditional success rate $s_j$ and, in
  parentheses, the share $\sigma_j$ of all acquired PDFs.}
  \label{fig:resolver}
\end{figure}

The cascade made \num{3641} download attempts (\cref{tab:resolver},
\cref{fig:resolver}). OpenAlex locations produced the largest share of PDFs
(490, \SI{39.9}{\percent}) at a conditional rate of \SI{26.9}{\percent}. The
arXiv group resolved 369 of 371 attempts; both failures were HTTP 404
responses. Unpaywall, the last step, received only records whose earlier
candidates had all failed or were absent, and still supplied 310 PDFs
(\SI{25.2}{\percent}); without it the run would have ended at 919 PDFs and a
yield of \SI{15.7}{\percent}. Attempts in the Crossref group, which includes
direct Crossref links as well as full-text links, succeeded in
\SI{18.0}{\percent} of cases. Direct links do not appear as a group of their
own, and because their labels follow the merged metadata rather than the URL
host, the group shares are approximate (\cref{sec:cascade}).

\begin{table}[tbp]
  \caption{Download attempts and successes by resolver group in Q500--NM
  (\cref{eq:resolver}). Rates are conditional on the cascade order.}
  \label{tab:resolver}
  \centering\small
  \begin{tabular}{@{}l S[table-format=4.0] S[table-format=4.0] S[table-format=2.1] S[table-format=3.1]@{}}
    \toprule
    \DDHeadRow
    \DDHead{Resolver group} & {\DDHead{Attempts $A_j$}} & {\DDHead{Successes $S_j$}} &
      {\DDHead{$s_j$ (\%)}} & {\DDHead{$\sigma_j$ (\%)}} \\
    \midrule
    Crossref  &  334 &  60 & 18.0 &  4.9 \\
    arXiv     &  371 & 369 & 99.5 & 30.0 \\
    OpenAlex  & 1819 & 490 & 26.9 & 39.9 \\
    Unpaywall & 1117 & 310 & 27.8 & 25.2 \\
    \midrule
    Total     & 3641 & 1229 & 33.8 & 100.0 \\
    \bottomrule
  \end{tabular}
\end{table}

\subsection{Relevance and acquisition}
\label{sec:precision}

\paragraph{Precision of the highest-scored records} Because the score saturates
(\cref{sec:relevance}), 169 retained records share the maximum $R=1$, 116 of
them first attributed to PubMed. The 100 labelled records all have $R=1$: they
are 100 of these 169 tied records, and their order within the tie carries no
information. Of the 100, 93 were relevant, a precision of 0.93 with a
\SI{95}{\percent} Wilson interval of $[0.86, 0.97]$ (\cref{eq:wilson}). We
report one value rather than precision at several rank cut-offs, because a
cut-off inside a tie is arbitrary.

\paragraph{Scores of the acquired corpus} The rest of the corpus scores much
lower (\cref{fig:relevance}b). Of the \num{1229} acquired PDFs,
\SI{59.4}{\percent} fall in the weak band $0.15\le R<0.40$,
\SI{28.9}{\percent} in the background band, \SI{7.6}{\percent} in the strong
band and \SI{4.1}{\percent} in the core band. The comb in the histogram
reflects the 0.1 step of the dominant weights (\cref{sec:relevance}), not a
property of the literature.

\paragraph{Yield by relevance band} Acquisition favours the weaker records
(\cref{fig:relevance}a). The yield falls from \SI{23.0}{\percent} in the weak
band to \SI{19.7}{\percent}, \SI{17.2}{\percent} and \SI{14.4}{\percent} in the
background, strong and core bands, and both factors fall with it: coverage from
0.56 to 0.44 and download success from 0.41 to 0.33. Part of the trend is
composition, since arXiv supplies \SI{8.4}{\percent} of the weak records but
only \SI{3.7}{\percent} of the core records. Excluding arXiv-attributed records
does not remove it: the yield of the remaining records still falls from
\SI{16.0}{\percent} in the weak band to \SI{11.4}{\percent} in the core band,
mainly through coverage (0.52 to 0.41).

\begin{DDWideFigure}[tbp]
  \centering
  \begin{minipage}[b]{0.40\linewidth}\centering
\pgfplotstableread{Data/q500_bands.dat}\bandata
\begin{tikzpicture}
  \begin{axis}[ddlabj, width=0.76\linewidth, height=0.52\linewidth,
      ybar=0.8pt, bar width=6pt, ymin=0, ymax=75,
      xtick=data, xticklabels from table={\bandata}{band},
      xticklabel style={font=\scriptsize, color=DDInk},
      enlarge x limits=0.16,
      ylabel={Percent of records},
      grid=none, ymajorgrids,
      legend style={at={(0.98,0.98)}, anchor=north east, font=\tiny, legend columns=3, /tikz/every even column/.append style={column sep=3pt}}, legend image code/.code={\draw[#1] (0cm,-0.08cm) rectangle (0.22cm,0.12cm);},
    ]
    \addplot[draw=DDTeal, fill=DDTeal!60]  table[x=idx, y=phi]{\bandata};
    \addplot[draw=DDOrange, fill=DDOrange!65] table[x=idx, y=psi]{\bandata};
    \addplot[draw=DDGreen, fill=DDGreen!80!black] table[x=idx, y=eta]{\bandata};
    \legend{$\phi$, $\psi$, $\eta$}
  \end{axis}
\end{tikzpicture}\\[-1pt]
    {\scriptsize\bfseries\color{DDNavy} a}
  \end{minipage}\hfill
  \begin{minipage}[b]{0.58\linewidth}\centering
\pgfplotstableread{Data/q500_relevance_pdfs.dat}\reldata
\begin{tikzpicture}
  \begin{axis}[ddlabj, width=0.80\linewidth, height=0.42\linewidth,
      xmin=0.1, xmax=1.02, ymin=0, ymax=380,
      xlabel={Normalised relevance score $R$}, ylabel={Acquired PDFs},
      xtick={0.15,0.4,0.6,0.8,1.0},
      xticklabel style={/pgf/number format/.cd, fixed, precision=2},
      grid=none, ymajorgrids]
    \fill[DDRed!6]    (axis cs:0.15,0) rectangle (axis cs:0.40,380);
    \fill[DDGold!8]   (axis cs:0.40,0) rectangle (axis cs:0.60,380);
    \fill[DDTeal!7]   (axis cs:0.60,0) rectangle (axis cs:0.80,380);
    \fill[DDGreen!10] (axis cs:0.80,0) rectangle (axis cs:1.00,380);
    \draw[DDRed, densely dashed, line width=0.6pt] (axis cs:0.15,0) -- (axis cs:0.15,380);
    \addplot[ybar interval, draw=DDNavy, fill=DDNavy!70, line width=0.3pt]
      table[x=lo, y=count]{\reldata} \closedcycle;
    \node[font=\tiny, text=DDRed, align=center, anchor=north] at (axis cs:0.275,372) {Weak\\59.4\%};
    \node[font=\tiny, text=DDGold!75!black, align=center, anchor=north] at (axis cs:0.50,372) {Background\\28.9\%};
    \node[font=\tiny, text=DDTeal, align=center, anchor=north] at (axis cs:0.70,372) {Strong\\7.6\%};
    \node[font=\tiny, text=DDGreen, align=center, anchor=north] at (axis cs:0.90,372) {Core\\4.1\%};
  \end{axis}
\end{tikzpicture}\\[-1pt]
    {\scriptsize\bfseries\color{DDNavy} b}
  \end{minipage}
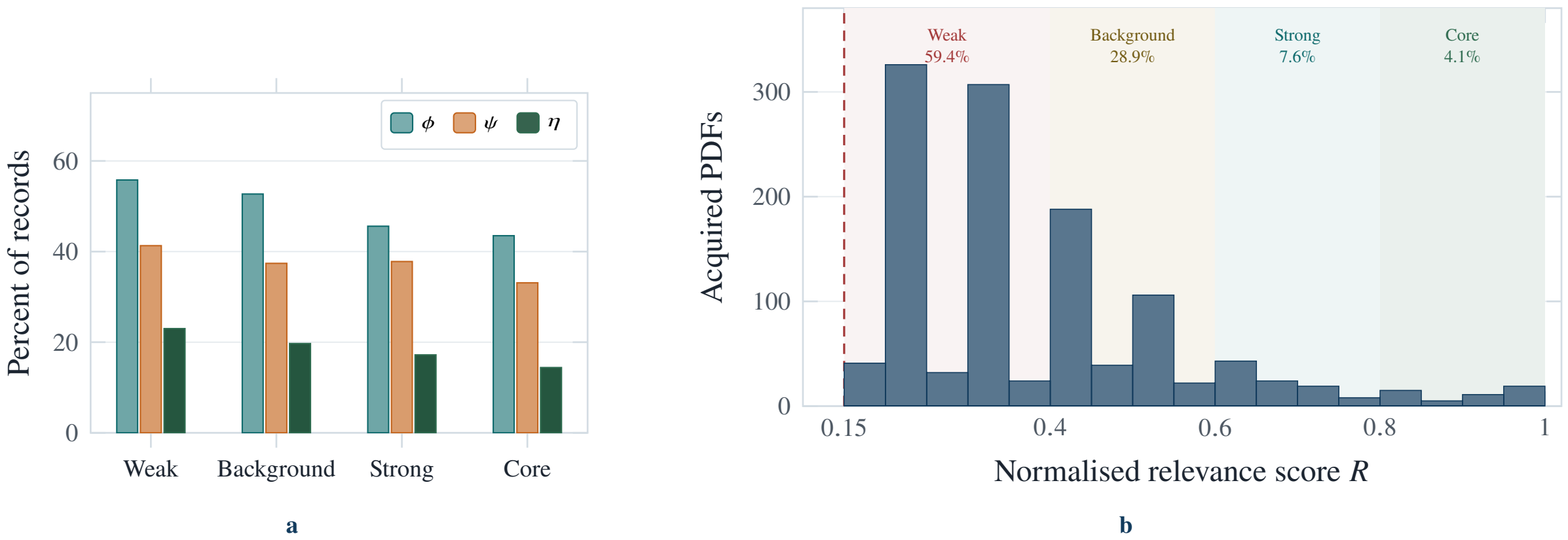
  \caption{Relevance and acquisition in Q500--NM. (a) URL coverage $\phi$,
  download success $\psi$ and yield $\eta$ of the retained records in each
  score band of \cref{tab:bands}; band sizes are \num{3169}, \num{1801}, 546 and
  347 records. (b) Relevance scores of the \num{1229} acquired PDFs in bins of
  0.05, shaded by band; the dashed line is the threshold $\theta$.}
  \label{fig:relevance}
\end{DDWideFigure}

\begin{EvidenceNote}
\textbf{Determined:}\hspace{0.35em}93 of 100 records at the maximum score are
relevant (Wilson lower bound 0.86), and the records with the highest scores are
the least likely to be acquired as full text.
\textbf{Not determined:}\hspace{0.35em}the precision of the corpus as a whole.
Most acquired PDFs score in the weak band, which the labelled sample does not
reach, and recall (the fraction of relevant literature that the pipeline finds)
was not measured.
\textbf{Implication:}\hspace{0.35em}the measured precision describes the
records a user would read first, and the acquired corpus is weighted towards
the less relevant end of the retained set.
\end{EvidenceNote}

\subsection{Citations and publication years}
\label{sec:composition}

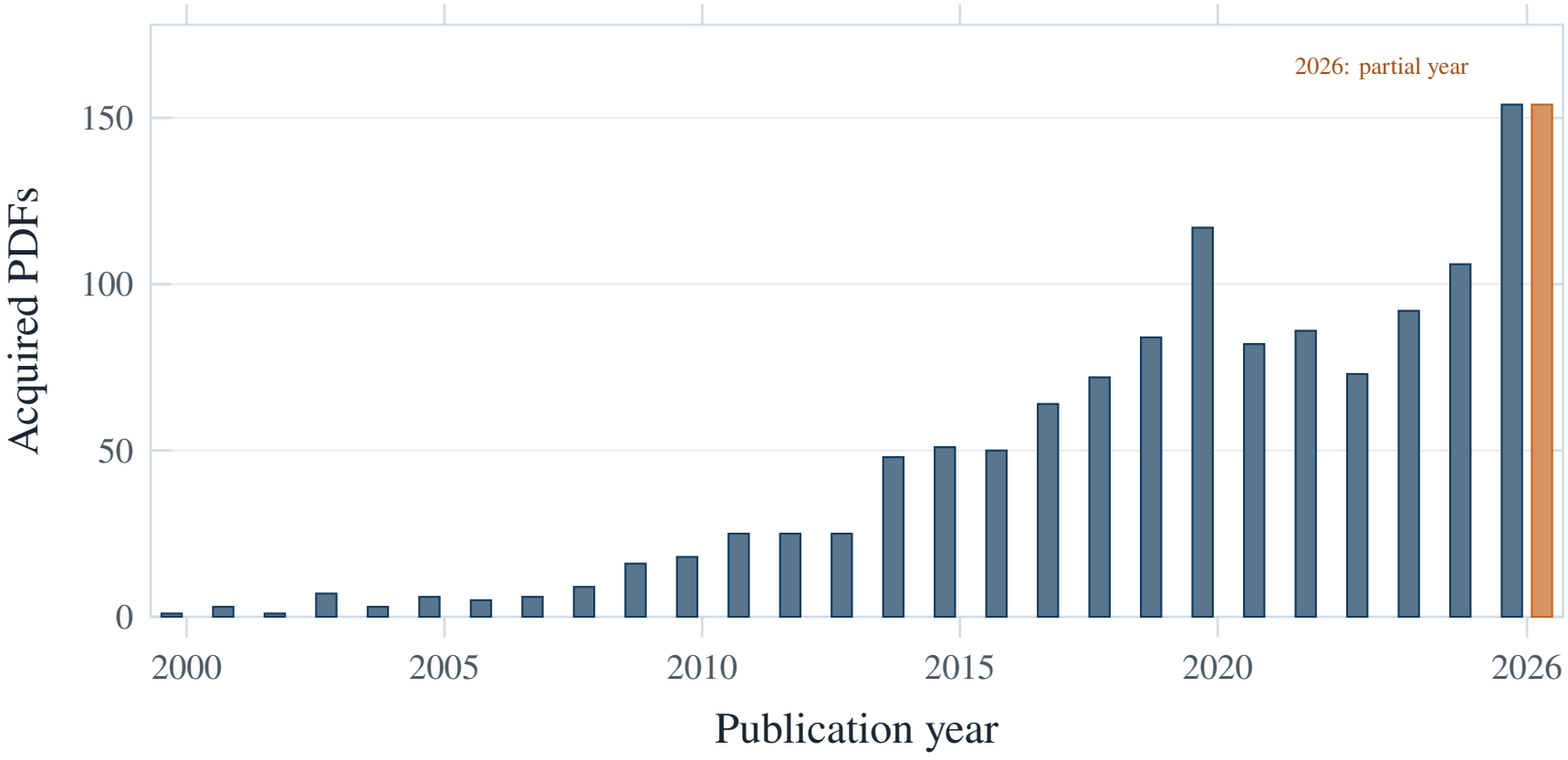
\begin{figure}[tbp]
  \centering
\pgfplotstableread{Data/q500_years.dat}\yeardata
\begin{tikzpicture}
  \begin{axis}[ddlabj, width=0.62\linewidth, height=0.26\linewidth,
      ybar, bar width=4.2pt, ymin=0, ymax=178,
      xmin=1999.3, xmax=2026.7,
      xtick={2000,2005,2010,2015,2020,2026},
      xticklabel style={/pgf/number format/.cd, 1000 sep={}},
      xlabel={Publication year}, ylabel={Acquired PDFs},
      grid=none, ymajorgrids]
    \addplot[draw=DDNavy, fill=DDNavy!70] table[x=year, y=count]{\yeardata};
    \addplot[draw=DDOrange, fill=DDOrange!70] coordinates {(2026,154)};
    \node[font=\tiny, text=DDOrange!80!black, anchor=east, align=right] at (axis cs:2025.2,165) {2026: partial year};
  \end{axis}
\end{tikzpicture}
  \caption{Publication year of the \num{1229} PDFs acquired in Q500--NM; 2026
  is a partial year.}
  \label{fig:years}
\end{figure}

Citation export succeeded for all retained records: \num{5666} entries
(\SI{96.6}{\percent}) came from DOI content negotiation and 197 were built
locally from the stored metadata. The acquired PDFs span 2000--2026 and rise
from fewer than ten per year through 2008 to 117 in 2020 (\cref{fig:years}).
The 154 PDFs from 2026, a partial year, are not a trend. Each query returns at
most 25 records per source, and this cut-off is not neutral in time: PubMed,
the largest source, is queried without an explicit sort order, and the order
of the E-utilities default can differ from the relevance ranking of web
PubMed. Setting the sort order explicitly removes this ambiguity.

\subsection{Cross-check on electro-optic materials}
\label{sec:transfer}

To test whether the pipeline depends on its first domain, we ran it on a field
with a different vocabulary, different journals and a different preprint
culture. Electro-optic materials change their refractive index in an applied
electric field (the Pockels effect) and are the basis of the modulators that
encode electrical signals onto light in optical communication
(\cref{fig:eo})~\cite{wang2018integrated, zhu2021integrated}. Their literature
reports material constants, such as the Pockels coefficient $r_{33}$ and the
extraordinary refractive index $n_e$, and device figures of merit, such as the
half-wave voltage $V_\pi$, the voltage--length product $V_\pi L$, the
modulation bandwidth and the optical loss. None of these terms overlaps with
the drug-delivery vocabulary, and electro-optic is on the out-of-scope list of
the nanoparticle ranker (\cref{tab:weights}), so the cross-check requires a
new vocabulary pack for M2, M4 and M8 and nothing else.

\begin{DDWideFigure}[tbp]
  \centering
\begin{tikzpicture}[
    x=1mm, y=1mm,
    plab/.style={font=\scriptsize\bfseries, text=DDNavy, anchor=north west, inner sep=0pt},
    ptitle/.style={font=\scriptsize\bfseries, text=DDNavy, anchor=north, inner sep=0pt},
    call/.style={font=\tiny, text=DDInk, align=left, inner sep=1pt},
    wg/.style={draw=DDTeal, line width=1.1pt},
    elec/.style={fill=DDGold!45, draw=DDGold!80!black, line width=0.3pt},
  ]
  \foreach \xa/\xb in {0/72, 75/122, 125/166} {
    \draw[DDRule, line width=0.4pt, rounded corners=2pt] (\xa,0) rectangle (\xb,40);
  }
  \node[plab] at (1.5,38.5) {a};  \node[ptitle] at (36,38.5) {Mach--Zehnder modulator (top view)};
  \node[plab] at (76.5,38.5) {b}; \node[ptitle] at (98.5,38.5) {One arm in cross-section};
  \node[plab] at (126.5,38.5) {c}; \node[ptitle] at (145.5,38.5) {What the literature reports};

  \fill[elec] (20,25.2) rectangle (52,29.5);
  \fill[elec] (20,17.0) rectangle (52,22.8);
  \fill[elec] (20,10.5) rectangle (52,14.8);
  \draw[wg] (4,18.5) -- (11,18.5) .. controls (15,18.5) and (15,24) .. (19,24) -- (53,24)
            .. controls (57,24) and (57,18.5) .. (61,18.5) -- (68,18.5);
  \draw[wg] (11,18.5) .. controls (15,18.5) and (15,16) .. (19,16) -- (53,16)
            .. controls (57,16) and (57,18.5) .. (61,18.5);
  \draw[DDInk, line width=0.3pt, ->, >={Stealth[length=1.2mm,width=1mm]}] (2,22) -- (8,22);
  \node[call, anchor=south] at (5,22.2) {light in};
  \draw[DDInk, line width=0.3pt, ->, >={Stealth[length=1.2mm,width=1mm]}] (63,22) -- (69,22);
  \node[call, anchor=south] at (66,22.2) {light out};
  \node[call, anchor=north] at (36,9.8) {gold electrodes, length $L$};
  \draw[DDInk, line width=0.3pt] (36,29.5) -- (36,32.5) node[call, anchor=south] {drive voltage $V(t)$};
  \node[call, anchor=west, text width=60mm] at (4,4.3) {The voltage shifts the phase of one arm against
    the other, which switches the output intensity.};

  \fill[DDGray!35] (78,7) rectangle (119,12);
  \node[call, anchor=west] at (78.5,9.5) {silicon substrate};
  \fill[DDNavy!10] (78,12) rectangle (119,17);
  \node[call, anchor=west] at (78.5,14.5) {silica};
  \fill[DDTeal!25] (78,17) rectangle (119,18.6);
  \fill[DDTeal!25] (95,18.6) -- (95.8,22.4) -- (101.2,22.4) -- (102,18.6) -- cycle;
  \fill[DDOrange!55] (98.5,19.9) ellipse (2.6 and 1.4);
  \fill[elec] (82,18.6) rectangle (92,21.2);
  \fill[elec] (105,18.6) rectangle (115,21.2);
  \foreach \yy in {19.4, 20.4} {
    \draw[DDRed!75, line width=0.35pt, ->, >={Stealth[length=0.9mm,width=0.8mm]}] (92.6,\yy) -- (94.4,\yy);
    \draw[DDRed!75, line width=0.35pt, ->, >={Stealth[length=0.9mm,width=0.8mm]}] (102.6,\yy) -- (104.4,\yy);
  }
  \draw[DDGray, line width=0.25pt] (98.5,22.4) -- (98.5,27.5);
  \node[call, anchor=south] at (98.5,27.3) {LiNbO$_3$ ridge with the optical mode};
  \node[call, anchor=south, text=DDRed] at (87,22.3) {field $E$};
  \node[call, anchor=north west] at (78,5.6) {Crystal axis $z$ lies along $E$, so $r_{33}$ applies.};

  \node[call, anchor=north west, text width=39mm] at (127,33.5) {%
    \textbf{Material}\\[0.2em]
    Pockels coefficient $r_{33}$ (pm/V)\\
    extraordinary index $n_e$\\[0.45em]
    \textbf{Device}\\[0.2em]
    half-wave voltage $V_\pi$, product $V_\pi L$\\
    modulation bandwidth (GHz)\\
    optical loss (dB/cm)\\[0.45em]
    \textbf{Material classes}\\[0.2em]
    LiNbO$_3$, BaTiO$_3$, organic\\
    electro-optic polymers};
\end{tikzpicture}
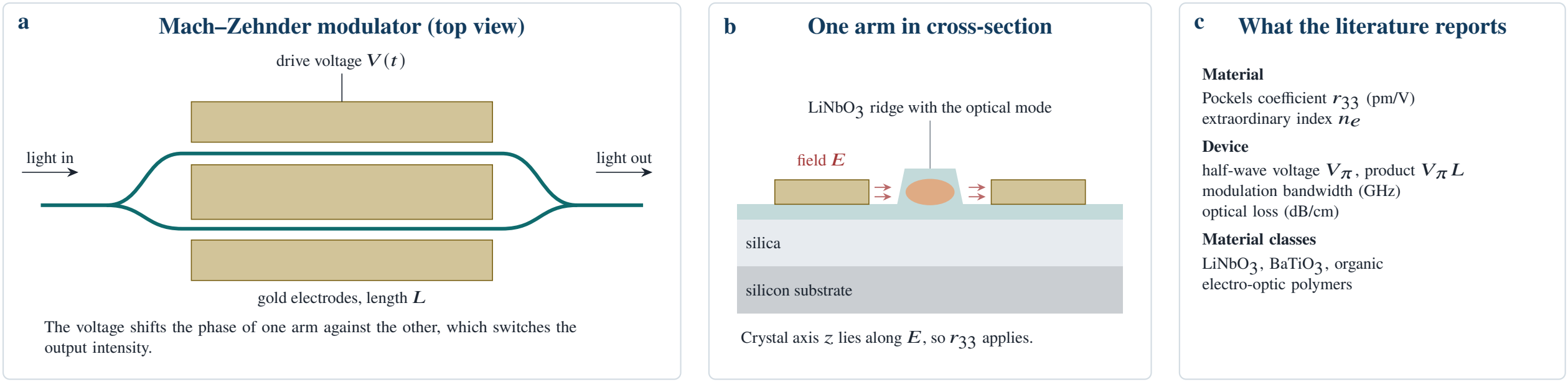
  \caption{The electro-optic cross-check domain. (a) A Mach--Zehnder modulator:
  light is split into two waveguide arms, a drive voltage $V(t)$ applied over
  electrodes of length $L$ shifts the optical phase, and recombination turns
  the phase difference into an intensity change. (b) Cross-section of one arm
  on thin-film lithium niobate (LiNbO$_3$); the in-plane field $E$ acts on the
  optical mode through the Pockels coefficient $r_{33}$. (c) Quantities that
  papers in this domain report: $n_e$ is the extraordinary refractive index and
  $V_\pi$ the voltage that shifts the phase by $\pi$. Adapted in simplified form
  from the device geometry of
  refs.~\cite{wang2018integrated, zhu2021integrated}.}
  \label{fig:eo}
\end{DDWideFigure}

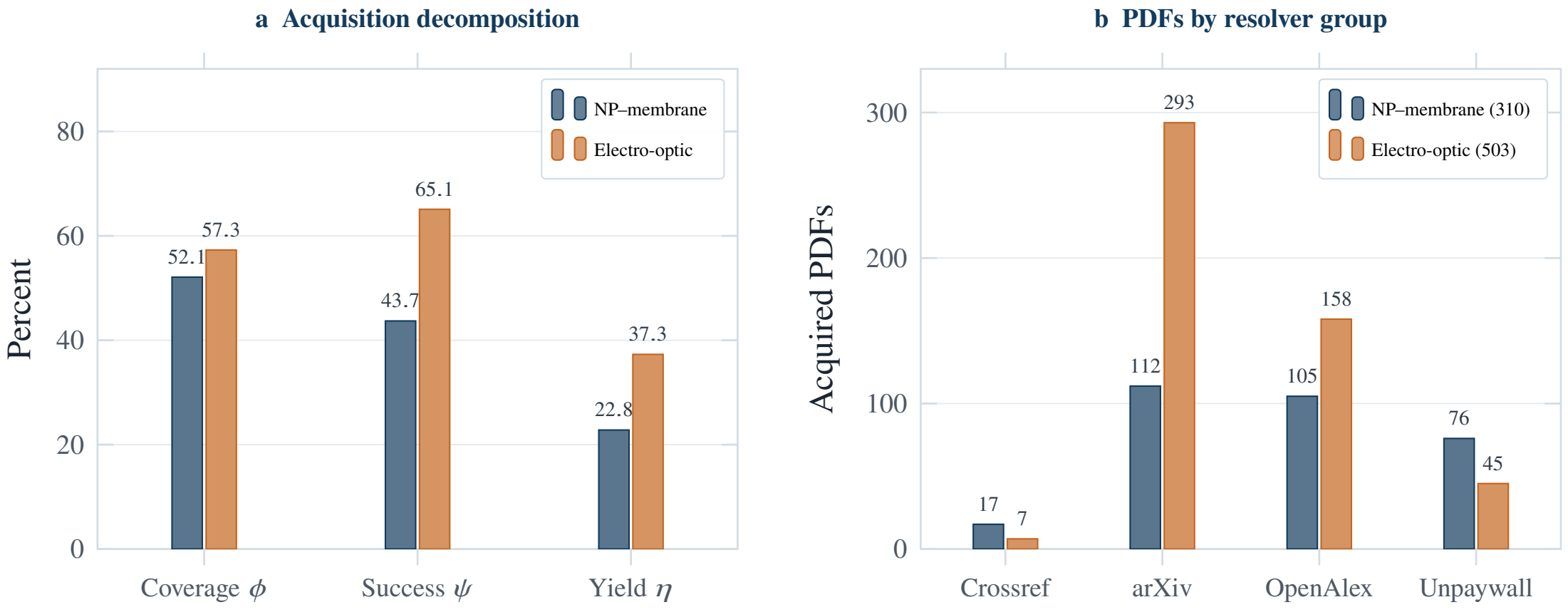
\begin{figure}[tbp]
  \centering
\pgfplotstableread{Data/q60_resolver.dat}\qres
\begin{tikzpicture}
  \begin{groupplot}[group style={group size=2 by 1, horizontal sep=17mm},
                    ddlabj, width=0.36\linewidth, height=0.27\linewidth]
  \nextgroupplot[
      ybar=1pt, bar width=8pt, ymin=0, ymax=92,
      symbolic x coords={phi,psi,eta}, xtick=data,
      xticklabels={{Coverage $\phi$},{Success $\psi$},{Yield $\eta$}},
      enlarge x limits=0.25,
      ylabel={Percent},
      grid=none, ymajorgrids,
      nodes near coords, every node near coord/.append style={font=\tiny, color=DDMeta},
      legend style={at={(0.98,0.98)}, anchor=north east, font=\tiny},
      title={\textbf{a}\enspace Acquisition decomposition}, title style={font=\scriptsize\bfseries}]
    \addplot[draw=DDNavy, fill=DDNavy!70] coordinates {(phi,52.1) (psi,43.7) (eta,22.8)};
    \addplot[draw=DDOrange, fill=DDOrange!70] coordinates {(phi,57.3) (psi,65.1) (eta,37.3)};
    \legend{NP--membrane, Electro-optic}
  \nextgroupplot[
      ybar=1pt, bar width=8pt, ymin=0, ymax=330,
      xtick=data, xticklabels from table={\qres}{resolver},
      enlarge x limits=0.18,
      ylabel={Acquired PDFs},
      grid=none, ymajorgrids,
      nodes near coords, every node near coord/.append style={font=\tiny, color=DDMeta},
      legend style={at={(0.98,0.98)}, anchor=north east, font=\tiny},
      title={\textbf{b}\enspace PDFs by resolver group}, title style={font=\scriptsize\bfseries}]
    \addplot[draw=DDNavy, fill=DDNavy!70] table[x=idx, y=nm]{\qres};
    \addplot[draw=DDOrange, fill=DDOrange!70] table[x=idx, y=eo]{\qres};
    \legend{NP--membrane (310), Electro-optic (503)}
  \end{groupplot}
\end{tikzpicture}
  \caption{Cross-check on electro-optic materials, with 60 queries per source. (a) URL coverage $\phi$,
  download success $\psi$ and yield $\eta$ for the nanoparticle--membrane and
  electro-optic runs. (b) Acquired PDFs by resolver group.}
  \label{fig:crossdomain}
\end{figure}

Q60--NM and Q60--EO ran the same pipeline logic with different vocabulary
packs (\cref{tab:configurations}) and retained similar numbers of records
(\num{1360} and \num{1349}). The yield rose from \SI{22.8}{\percent} for
nanoparticle--membrane interaction to \SI{37.3}{\percent} for electro-optic
materials (\cref{fig:crossdomain}a). Decomposing it with \cref{eq:yield} shows
where the gain came from: coverage rose only from 0.52 to 0.57, while download
success rose from 0.44 to 0.65. Most of the difference is composition. arXiv
supplies \SI{24.4}{\percent} of the retained electro-optic records against
\SI{8.5}{\percent} of the nanoparticle records, and almost all of its records
become PDFs: the electro-optic run obtained 293 of its 503 PDFs
(\SI{58.3}{\percent}) through the arXiv group, against 112 of 310
(\SI{36.1}{\percent}) for the nanoparticle run (\cref{fig:crossdomain}b).
Download success outside arXiv-attributed records also rose, from 0.33 to 0.40.
The smaller nanoparticle run agrees with the main run in coverage (0.52 against
0.53) and lies four points higher in download success (0.44 against 0.39).

\begin{KeyFinding}[What the cross-check shows]
Replacing the vocabulary pack was sufficient to run the pipeline in a second
domain without any change to its logic. The higher yield in that domain comes
from download success, largely because a larger share of the literature is on
arXiv, and not from better metadata coverage. The relevance of the
electro-optic corpus was not labelled, so the cross-check shows that the
acquisition stage carries over; whether the ranking carries over equally well
remains to be measured.
\end{KeyFinding}

\section{Discussion}
\label{sec:discussion}

\subsection{What the measurements show}
\label{sec:establish}

The pipeline turns a domain vocabulary into a ranked, deduplicated, citable and
provenance-logged PDF corpus without manual filtering, and each stage carries a
number that can be compared across runs, domains and pipelines. This is the
point of reporting corpus construction as a stage in its own right: the corpus
bounds the recall of every retrieval and extraction step built on it.

Three results follow. First, the sources are complementary at the retrieval
depth used: \SI{95}{\percent} of the retained records came from one source
only, and no single source covered more than \SI{41}{\percent} of the retained
set or of the acquired PDFs (\cref{fig:overlap}). A single-source design would
have lost more than half of the corpus. Second, acquisition, not the search,
loses the largest share of the relevant records (\cref{fig:funnel}), and the
factorisation of \cref{eq:yield} separates its two causes. In the main run,
download success outside arXiv is close to 0.30 whatever the source, and
coverage decides the yield (\cref{fig:sources}b); the electro-optic cross-check
moves the other factor, because more of that literature is on arXiv. Coverage
improves with more open-location indices; success improves with better handling
of the hosts that those indices point to. Third, acquisition is not neutral with
respect to relevance: the yield falls from \SI{23}{\percent} in the weakest
score band to \SI{14}{\percent} in the strongest (\cref{fig:relevance}a), so a
full-text corpus built from open-access copies under-represents the records
that the ranker judges most relevant. A downstream extractor that reads only the
acquired PDFs inherits this skew.

\subsection{Limitations}
\label{sec:limits}

\begingroup
\tcbset{ddjcallout/.append style={breakable}}
\begin{Limitation}
\Lead{Evaluation scope.} Precision was measured on 100 of the 169 records that
share the maximum score. Precision within each score band, corpus-level
precision and recall were not measured, and the electro-optic corpus was not
labelled.

\Lead{Lexical scoring.} The relevance function is hand-weighted and lexical.
It reads the DOI and URL and, for OpenAlex records, the journal name as well as
the title and abstract, so a venue such as a drug-delivery journal can add
signal by itself. Records without an abstract are scored from their title and
identifiers alone, and PubMed records keep only the first section of a
structured abstract and carry no author list.

\Lead{Open-access bias.} Only openly accessible PDFs are acquired, so the
corpus over-represents preprints and open-access venues relative to the
literature retrieved, and, as shown above, under-represents the highest-scored
records.

\Lead{Overlap at fixed depth.} Source overlap was measured with 25 records per
query and with matching on DOI or normalised title, so it is a property of this
retrieval depth, and preprint and journal versions of one paper count as two
records (\cref{sec:overlap}).

\Lead{Non-article records.} Crossref also indexes peer-review documents,
meeting abstracts and notices. Among the \num{5863} retained records of the
main run, 81 (\SI{1.4}{\percent}) are of this kind: 35 decision letters,
author responses or editor's evaluations, 30 meeting abstracts and 16
corrections or retractions. Three of them reached the PDF corpus.

\Lead{Deduplication by title.} Records without a DOI are merged on their
normalised title, and the database check falls back to the title even when two
records carry different DOIs. Two different papers with identical titles are
therefore merged into one.

\Lead{File-name collisions.} PDF file names are the first 80 characters of the
sanitised title, and an existing valid file is reused. Papers whose titles
differ only after the 80th character therefore share one file. In each
nanoparticle run this affected one pair, Parts I and II of the same study
series~\cite{Jenkins2007SilicaPartI, Jenkins2007SilicaPartII}; all counts of
PDFs in this paper are of distinct files.
\end{Limitation}
\endgroup

\subsection{Extensions within reach}
\label{sec:extensions}

Most of these limitations have short fixes that need no change to the design.
A stratified sample of labelled records from each score band would give
corpus-level precision and a calibrated threshold. A work-type filter on
Crossref (\Code{type:journal-article} and preprint types) removes review
documents and meeting abstracts. Appending a DOI hash to each file name removes
the collision, labelling each download by the host of its URL makes the
resolver shares exact, and storing the list of contributing sources with each
record makes overlap a direct output of the run. The two acquisition levers
suggest two additions to the cascade: a PubMed Central and Europe PMC step
keyed on the PMCID would raise coverage where it is lowest, and reading the
\Code{citation\_pdf\_url} tag of a returned landing page could raise download
success for hosts that serve an HTML page in place of the PDF. Finally, the
hand-tuned weights of \cref{eq:score} can be replaced by a ranker trained on
labelled records, with the lexical score kept as an interpretable baseline.

\begin{OpenQuestion}
What recall does the pipeline achieve? Answering it requires an independent
reference set, for example the included studies of a published systematic
review in the domain, against which the retrieved and the acquired records can
both be checked.
\end{OpenQuestion}

\subsection{A domain-agnostic approach and outlook}
\label{sec:outlook}

Only the vocabulary pack is specific to a domain (\cref{sec:adaptation}). The
query engine, the four retrievers, rate control, deduplication, the relevance
function's structure, the PDF cascade and the provenance log are reused
unchanged, as the electro-optic cross-check showed (\cref{sec:transfer}). The
same core can therefore be pointed at other fields of science and engineering,
such as electrode and electrolyte materials for energy storage, and at
literatures outside science, such as law, policy or economics, wherever
Crossref, OpenAlex or a comparable index covers the field
(\cref{fig:outlook}). PubMed and arXiv contribute little outside biomedicine
and the physical sciences, so for such fields the set of sources is part of the
configuration as well.

Corpus construction is the first step of a longer chain. Once the PDFs are
acquired, AI tools can be built on them for data mining: language models that
extract property values, synthesis and processing conditions, and measurement
methods from the full text, together with the source of each value. Harmonised
into consistent units and linked back to the source papers, these values form
an AI-ready database, the missing resource identified in
\cref{sec:intro}~\cite{datta2026autonomous}. For nanoparticle drug delivery,
such a database would relate size, shape, stiffness and surface chemistry to
circulation, tumour accumulation and uptake (\cref{fig:motivation}); for
energy and electro-optic materials, it would relate composition and structure
to the figures of merit of devices. Machine-learning models trained on these
databases can then support AI-driven materials discovery, in the way that
curated databases such as the Materials Project already support inorganic
materials design~\cite{Jain2013}. The measurements of this paper, and in
particular the open-access bias against the most relevant records, determine
how complete such a database can be.

\begin{DDWideFigure}[tbp]
  \centering
\begin{tikzpicture}[
    x=1mm, y=1mm,
    ptitle/.style={font=\scriptsize\bfseries, text=DDNavy, anchor=south, inner sep=0pt},
    pack/.style={rounded corners=1.5pt, line width=0.45pt, font=\tiny, align=left,
                 text width=33mm, minimum height=8.6mm, inner sep=1.8pt},
    done/.style={pack, draw=DDGreen!65, fill=DDGreen!6},
    next/.style={pack, draw=DDGray!80, fill=white, dashed},
    stepbox/.style={rounded corners=1.5pt, line width=0.45pt, font=\tiny, align=center,
                 text width=27mm, minimum height=9.5mm, inner sep=1.6pt},
    tag/.style={font=\tiny\itshape, text=DDMeta, inner sep=0pt},
  ]
  \node[ptitle, anchor=south west] at (1.5,50) {Vocabulary packs (domain specific)};
  \node[done] (p1) at (19,43.5) {\textbf{Nanoparticle drug delivery}\\anchors, templates, weights\\[-1pt]{\color{DDGreen}this paper, main runs}};
  \node[done] (p2) at (19,33)   {\textbf{Electro-optic materials}\\Pockels coefficient, modulators\\[-1pt]{\color{DDGreen}this paper, cross-check}};
  \node[next] (p3) at (19,22.5) {\textbf{Energy storage}\\electrodes, electrolytes,\\capacity, cycle life};
  \node[next] (p4) at (19,12)   {\textbf{Other sciences}\\catalysis, climate, biology};
  \node[next] (p5) at (19,1.5)  {\textbf{Beyond science}\\law, policy, economics,\\education, social science};

  \node[ptitle] at (66,50) {Domain-independent core};
  \fill[DDNavy!5] (46,-3.2) rectangle (86,48);
  \draw[DDNavy!60, line width=0.55pt, rounded corners=2pt] (46,-3.2) rectangle (86,48);
  \foreach \t/\y in {{Anchored query generation}/42,
                     {Four-source retrieval, rate control}/34,
                     {Year check, merge, deduplication}/26,
                     {Relevance score and threshold}/18,
                     {Cascading PDF resolver}/10,
                     {Provenance log in SQLite}/2} {
    \node[ddmethod, font=\tiny, text width=34mm, minimum height=5.6mm, inner sep=1.2pt] at (66,\y) {\t};
  }
  \foreach \y in {39.2, 31.2, 23.2, 15.2, 7.2} {
    \draw[ddflow] (66,\y) -- ++(0,-1.6);
  }
  \foreach \p/\y in {p1/43.5, p2/33, p3/22.5, p4/12, p5/1.5} {
    \draw[DDGray, line width=0.45pt, -{Stealth[length=1.6mm,width=1.3mm]}] (\p.east) -- (45.6,\y);
  }

  \node[ptitle] at (128,50) {From full text to discovery};
  \node[stepbox, draw=DDTeal!65, fill=DDTeal!5]   (s1) at (110,40) {\textbf{Validated PDF corpus}\\with citations and provenance};
  \node[stepbox, draw=DDGray!80, fill=white, dashed] (s2) at (146,40) {\textbf{AI-based data mining}\\LLM extraction of values,\\methods and conditions};
  \node[stepbox, draw=DDGray!80, fill=white, dashed] (s3) at (146,20) {\textbf{AI-ready database}\\harmonised units,\\linked to source papers};
  \node[stepbox, draw=DDGray!80, fill=white, dashed] (s4) at (110,20) {\textbf{AI-driven discovery}\\property prediction,\\generative design};
  \draw[ddflow] (86,40) -- (s1.west);
  \draw[ddflow] (s1) -- (s2);
  \draw[ddflow] (s2) -- (s3);
  \draw[ddflow] (s3) -- (s4);
  \node[tag, align=left, anchor=north west] at (93,5.5) {Solid: demonstrated in this paper.\\Dashed: future work.};
\end{tikzpicture}
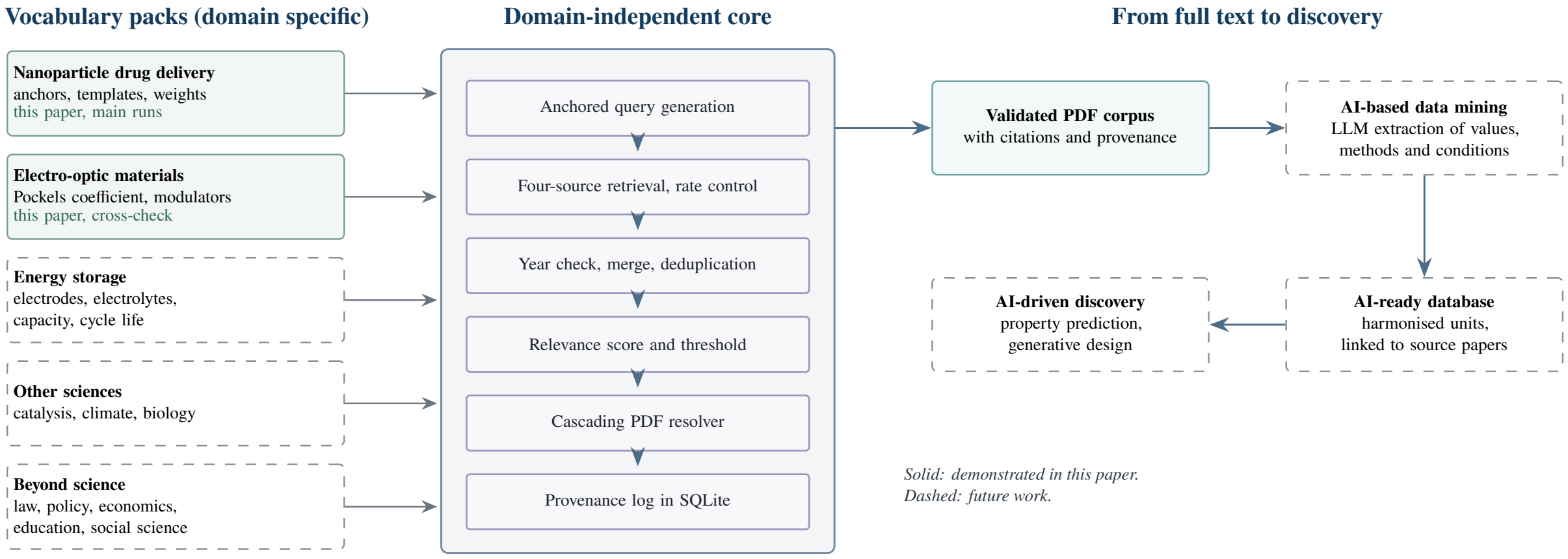
  \caption{A domain-agnostic pipeline. Left: each domain is described by a
  vocabulary pack of anchor terms, templates, weights and themes; the
  nanoparticle drug-delivery and electro-optic packs are used in this paper,
  and the others illustrate possible applications. Centre: the
  domain-independent core, reused unchanged. Right: the acquired PDF corpus is
  the input to AI-based data mining, an AI-ready database and AI-driven
  discovery, which are future work.}
  \label{fig:outlook}
\end{DDWideFigure}

\section{Conclusion}
\label{sec:conclusion}

We built and evaluated an open, resumable pipeline that constructs a
domain-specific literature corpus from four scholarly sources. Anchored
template families give broad but controlled query coverage, and the four
sources return largely disjoint sets of relevant records, so that no single
source supplies more than \SI{41}{\percent} of the corpus. A transparent
weighted lexical score selects records of which \SI{93}{\percent} are relevant
at the top of the ranking, and a five-step resolver cascade turns
\SI{21}{\percent} of the retained records into validated full text.
Factorising that yield shows that, outside arXiv, the supply of open-access
locations, not the success of retrieving them, decides how much full text a
source contributes; the same factorisation explains the higher yield of the
electro-optic cross-check, and shows that the most relevant records are the
least likely to be acquired. Because the domain enters only through the
vocabulary pack, the pipeline is domain agnostic and can be applied to other
fields, within science and beyond it. Corpus construction can thus be reported
and compared as a stage with measurable properties that bound every downstream
step of an AI-driven knowledge-generation pipeline, from data mining to
AI-ready databases and materials discovery.

\begin{Reproducibility}
Each run is stored under \Code{RUNDIR/<run\_name>/} with its SQLite database,
record table, generated query catalogue, failed-query log, BibTeX file, PDFs and
analytics. Every number in \cref{sec:results} is computed from the three run
databases, and every figure is drawn by \Code{pgfplots} from the tables in the
\Code{Data/} folder of the manuscript source. Rerunning a configuration requires
the vocabulary pack, the run profile of \cref{tab:configurations}, and API
credentials for OpenAlex and, optionally, NCBI; results will differ slightly
from those reported because the indices change over time.
\end{Reproducibility}

\begin{Declarations}
\AuthorContributions{%
  Z.S.J.: methodology, software, investigation, data curation, formal
  analysis, visualisation, writing (original draft). D.D.: conceptualisation,
  methodology, supervision, writing (review and editing), funding
  acquisition.}
\Funding{%
  This work was supported by the NJIT Gary Thomas Fellowship.}
\DataAvailability{%
  The three run databases, exported record tables, generated query
  catalogues, failed-query logs and the manual relevance labels will be
  deposited with an archived DOI at submission. The tables from which every
  figure in this paper is drawn are included with the manuscript source.}
\CodeAvailability{%
  The pipeline is available at
  \url{https://github.com/ZiniaJoti/corpus-construction-pipeline}. An archived
  release with a DOI will be cited at submission.}
\CompetingInterests{The authors declare no competing interests.}

  
\Acknowledgments{%
  The authors acknowledge the Advanced Cyberinfrastructure Coordination
  Ecosystem: Services \& Support (ACCESS) for computational resources
  (allocations DMR180013 and MAT250009).}
\end{Declarations}

\bibliographystyle{unsrtnat}
\bibliography{references}

\DDAppendices
\section{Worked scoring example}
\label{app:example}

The record below is the first test case shipped with M4.

\begin{quote}\small
\textbf{Title.} Nanoparticle elasticity directs tumor uptake.\\
\textbf{Abstract.} Soft polymer--lipid nanoparticles with low Young's modulus
show enhanced tumor penetration, cellular uptake, and improved cancer drug
delivery.
\end{quote}

\noindent
Distinct patterns matched: two nanoparticle patterns (\textit{nanoparticle},
\textit{nanoparticles}), two mechanical patterns (\textit{elasticity},
\textit{Young's modulus}), and four membrane, uptake and delivery patterns
(\textit{tumor penetration}, \textit{cellular uptake}, \textit{drug delivery},
\textit{cancer drug delivery}); no other group matches. Then
\begin{align*}
  \textstyle\sum_g w_g\min(n_g,4) &= 4.0\times2 + 4.5\times2 + 4.0\times4 = 33,\\
  B &= 5 + 5 + 4 + 6 = 20, \qquad P = 0,\\
  R_{\mathrm{raw}} &= 53, \qquad R=\min(1,\,53/40)=1 .
\end{align*}
A title and a one-sentence abstract therefore saturate the score. By contrast, a record
titled \textit{Green synthesis of silver nanoparticles for wastewater
treatment} matches one nanoparticle pattern only, scores
$R=4/40=0.10<\theta$, and is excluded.

\end{document}